\documentclass[twocolumn]{aastex631}

\graphicspath{{./figures/}}

\usepackage{amsmath,amssymb}
\usepackage{graphicx}
\usepackage{journal_abbreviations}
\AtBeginDocument{}
\shorttitle{Helium-Silicate Miscibility in Exoplanets}
\shortauthors{Gupta \& Deng}

\begin{document}

\title{Helium-silicate miscibility in super-Earths and sub-Neptunes}

\correspondingauthor{Akash Gupta, Jie Deng}
\email{akashgpt@princeton.edu, jie.deng@princeton.edu}

\author[0000-0002-2006-7769]{Akash Gupta}
\affiliation{Department of Astrophysical Sciences, Princeton University, Princeton, NJ 08544, USA}
\affiliation{Department of Geosciences, Princeton University, Princeton, NJ 08544, USA}

\author[0000-0001-5441-2797]{Jie Deng}
\affiliation{Department of Geosciences, Princeton University, Princeton, NJ 08544, USA}

\begin{abstract}
Sub-Neptunes and super-Earths are thought to form with primordial hydrogen-helium envelopes above silicate magma oceans. Helium, about a quarter of such an envelope's mass, is usually treated as weakly soluble, yet its solubility is known only far below the temperatures of their mantle-envelope boundaries. We perform two-phase coexistence simulations of fluid helium and silicate melt across 2000-10,000 K and 0.1-140 GPa, using a machine-learning inter-atomic potential trained on r$^2$SCAN density functional theory. Although helium is a noble gas, we find that it becomes completely miscible with the melt at high temperature, and compression can restore phase separation. The fitted pressure at which a miscibility gap opens rises from approximately 2 GPa at 7,000 K to 40 GPa at 10,000 K, opposite to the reported pressure dependence of hydrogen–silicate miscibility. Below this miscibility temperature, helium dissolves at a cost in enthalpy that entropy overcomes with heating, so its solubility rises steeply and, even at 6000 K, reaches up to an order of magnitude more than planetary evolution models assume today. The mantle-envelope boundaries of young planets may start in the one-phase regime, so magma oceans could dissolve helium without a thermodynamic limit. Both hydrogen and helium may then be completely miscible with magma oceans. If so, helium might exsolve first and hydrogen later as a planet cools. Even without atmospheric loss, this may cause the atmosphere's hydrogen-to-helium ratio to first fall and then rise over time. The abundance of chemically inert helium may thus have observable imprints of such atmosphere-interior interactions.
\end{abstract}



\section{Introduction}\label{sec:introduction}

Planets between the sizes of the Earth and Neptune, super-Earths and sub-Neptunes, are the most common type of planets yet observed \citep[e.g.,][]{fressin2013a,bean2021a}. They are thought to have accreted envelopes of nebular hydrogen and helium of a few percent of their mass, many of which were later partly or completely lost \citep{fulton2017a,lopez2013a,owen2013a,jin2018a,howe2015a,owen2017a,ginzburg2018a,gupta2019a,misener2026a}. Beneath such an envelope, accretion heat and the blanketing, optically thick gas can keep the interior molten as a global silicate magma ocean \citep[e.g.,][]{hayashi1979a,ginzburg2016a,kite2020b,schlichting2022a,tejada2026a}. The mantle-envelope boundaries of such sub-Neptunes and young super-Earths, and the Earth after its Moon-forming impact, may thus reach ten to twenty thousand kelvin \citep[e.g.,][]{nakajima2015a,hosono2019a,young2024a,tang2026b,tejada2026a}. The solubility of helium in silicate melt, however, has been measured only near 1 bar below about 1900 K \citep{jambon1986a,lux1987a} and in chondritic melt up to 17 GPa and 2890 K \citep{bouhifd2013a}. Calculations based on classical force fields and density functional theory at 1600-2500 K find it small but rising with temperature \citep{guillotsator2012a,wang2023a}. Evolution and equilibrium models therefore rely on these low-temperature solubilities, often extrapolated over thousands of kelvin \citep[e.g.,][]{gupta2025b,tang2026b,kobayashi2026a,hakim2026a}, and whether helium and silicate separate at all under possible conditions is unknown. 

Envelope and interior have long been treated as separate reservoirs, yet hydrogen dissolves in and reacts with magma in large amounts \citep{chachan2018a,kite2019b,schlichting2022a,young2023a,gilmore2026a,caracas2026a} and becomes miscible with silicate above a few thousand kelvin \citep{gilmore2026a}. Helium, by contrast, is usually left out of models of envelope-interior interaction \citep[e.g.,][]{rogers2025a,tejada2026a} or treated as a weakly soluble spectator. Yet because fluid helium typically does not chemically react to convert into other species, if it partitions appreciably between the envelope and the magma ocean, helium's atmospheric abundance could help trace the degree of atmosphere-interior interaction, as other noble gases do for the Earth \citep[e.g.,][]{mukhopadhyay2012a,burnard2013a}. Escaping helium is observed through absorption by metastable helium at 1083 nm \citep[e.g.,][]{spake2018a,oklopcic2018a}, including from sub-Neptunes \citep[e.g.,][]{zhang2023a,ahrer2025a}.

Here we thus investigate the interaction of helium with a silicate magma ocean at conditions relevant to the mantle-envelope boundaries of Earth- to Neptune-size planets. Experiments at such conditions are difficult, but quantum mechanical methods offer a robust predictive pathway. Molecular dynamics simulations based on density functional theory \citep[DFT;][]{kohn1965a,car1985a} have been widely used to study planetary materials \citep[e.g.,][]{cavazzoni1999a,stixrude2005a,morales2009a}. With a non-empirical exchange-correlation functional, DFT is fitted to no particular material or state and therefore applies across compositions, pressures and temperatures, including where materials dissociate, ionize and react. Its computational cost, however, confines calculations to a few hundred atoms over tens of picoseconds, too small and too short to resolve and equilibrate coexisting phases and their interfaces. Machine-learning inter-atomic potentials (MLPs) trained on DFT approach its accuracy at a cost that grows only linearly with the number of atoms \citep{behler2007a,zhang2018a,zhang2018b,batatia2022a}, enabling studies at far larger sizes, longer timescales and greater compositional complexity \citep[e.g.,][]{cheng2020b,zhang2021a,chang2024a,luo2026a,gupta2026a,deng2023b}. We thus use ALCHEMY, an automated active-learning framework that couples the training of neural networks, electronic-structure calculations based on DFT and molecular dynamics with enhanced sampling to iteratively build an MLP (Appendix \ref{app:methods}). The DFT training dataset that underlies this MLP spans a wide compositional space from pure silicate to pure helium across $\sim$1600-12,000 K and 0.05-180 GPa and is based on the r$^2$SCAN meta-generalized gradient approximation \citep[meta-GGA;][]{furness2020a,sun2015a}.

This model allows us to conduct simulations to determine the binary phase diagram of helium and silicate, with MgSiO$_3$ composition taken as representative of the rocky mantles of planets with Earth-like interiors. We examine how the solubility of helium changes with temperature, pressure and composition, and whether helium becomes miscible with the magma at all. We further describe these phase relations with a thermodynamic model fitted to our simulations and investigate the energetics and entropy that govern mixing. Finally, we discuss what our findings imply for the evolution of sub-Neptunes, super-Earths and the early Earth, and for the hydrogen-to-helium (H/He) ratio of their atmospheres.

\section{Results}\label{sec:results}

\begin{figure*}[ht!]
\centering
\includegraphics[width=\textwidth,trim=0 20 0 0,clip]{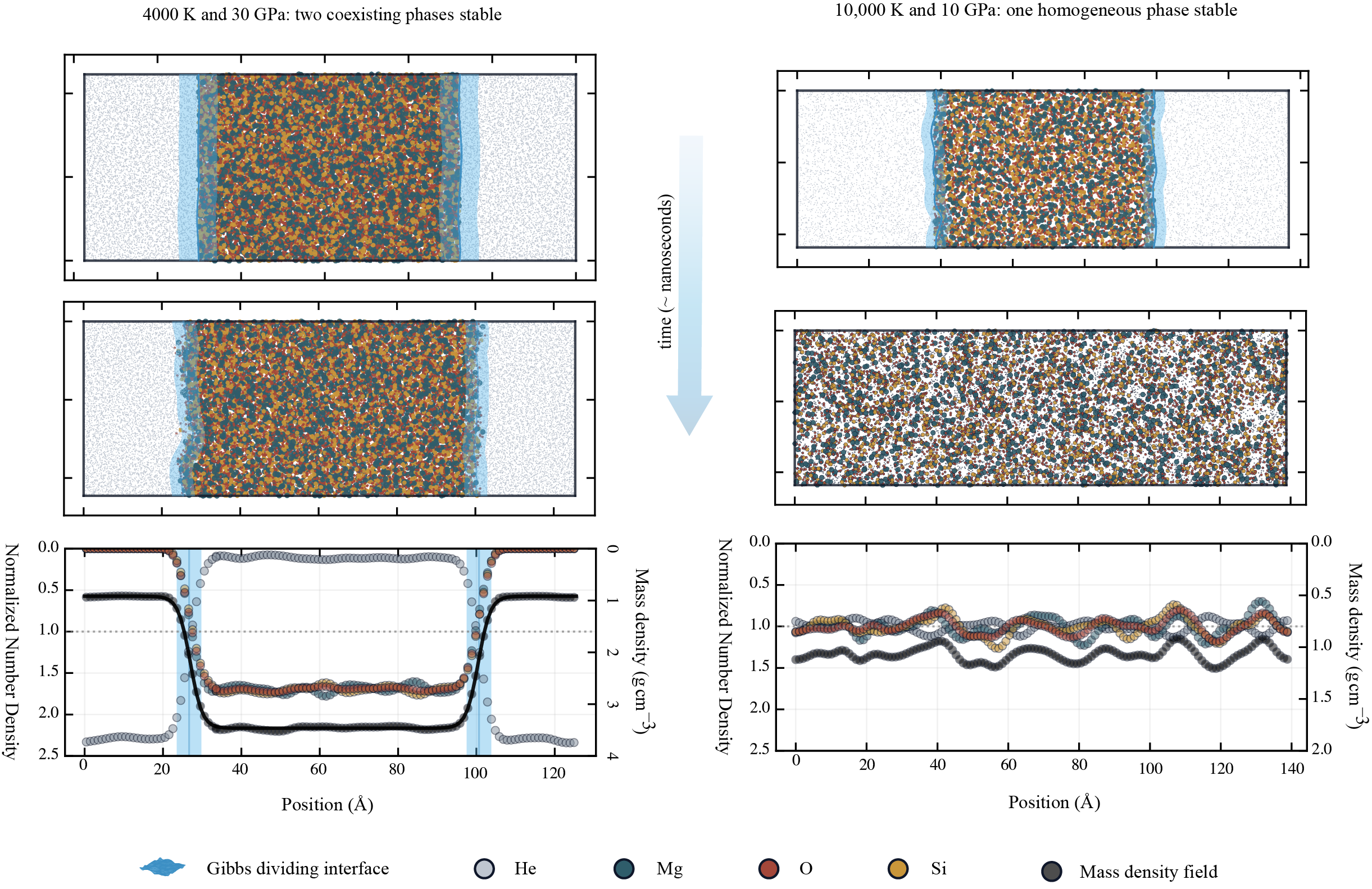}
\caption{Snapshots of two-phase simulations of the helium-silicate system, both at $x_{\rm He}^{\rm bulk}=0.83$ (16.6 wt\% helium). Left: 4000 K and 30 GPa (29,160 atoms). Right: 10,000 K and 10 GPa (13,720 atoms). Top row: the initial condition, a slab of MgSiO$_3$ joined to helium fluid along the long axis of the cell. Middle row: the final configuration, after several nanoseconds. Bottom row: profiles of the final configuration along the long axis, in which colored circles (left axis) are the number density of each element divided by its mean over the cell, and black circles (right axis) the mass density. In the left panel, the black curve is a hyperbolic-tangent fit to the mass density (Appendix \ref{app:analysis}). Blue lines mark the Gibbs dividing surface, and the light blue bands around them the corresponding transition zone, or interface, between the two phases. At 4000 K, helium-rich and silicate-rich phases coexist, whereas at 10,000 K they mix into a single homogeneous phase.
}
\label{fig:setup} 
\end{figure*}

\subsection{Two-phase simulations and coexistence (binodal) surface}\label{sec:setup}

To investigate the binary system of helium and fluid MgSiO$_3$, we use the phase coexistence method \citep[e.g.,][]{gupta2025a,gilmore2026a,gupta2026a,luo2026a}. Each simulation starts from two equilibrated slabs, one of pure MgSiO$_3$ and another of helium fluid, joined across a planar interface as shown in the top panels of Figure \ref{fig:setup}. Across 81 simulations spanning 2000 to 10,000 K and 0.1 to 140 GPa, we let each setup evolve until it reaches a dynamic equilibrium — the slabs exchange material and either retain two phases of distinct composition (left panel in Figure \ref{fig:setup}) or mix into one homogeneous fluid (right panel in Figure \ref{fig:setup}). We identify two phases from a density contrast along the cell that persists in time, and measure their compositions only from atoms away from the interface by identifying a Gibbs dividing surface (Figure \ref{fig:setup} and Appendix \ref{app:analysis}).

We express the composition of a fluid in terms of its helium content, as a mole fraction $x_\text{He}$ or as a mass fraction $w_\text{He}$, defined as
\begin{equation}
x_{\rm He}=\frac{N_{\rm He}}{N_{\rm He}+N_{{\rm MgSiO}_3}}=\frac{N_{\rm He}}{N_{\rm He}+N_{\rm Mg}}, \text{and}
\label{eq:xHe}
\end{equation}
\begin{equation}
w_{\rm He}=\frac{m_{\rm He}N_{\rm He}}{m_{\rm He}N_{\rm He}+m_{\rm MgSiO_3}N_{\rm Mg}}.
\label{eq:wHe}
\end{equation}
$N_{\rm He}$ and $N_{\rm Mg}$ count helium and magnesium atoms in the phase, and $m_{\rm He}$ and $m_{\rm MgSiO_3}$ are the molar masses. We assume the silicate retains its stoichiometry in the fluid phases. This is not accurate in the helium-rich phase, but quantitatively this assumption has minimal implications for our primary results (Figure \ref{fig:elemental}). 

$x_{\rm He}^{\rm bulk}$ represents the bulk composition or mole fraction of a simulated system. We simulate $x_{\rm He}^{\rm bulk}$ = 0.17, 0.42, 0.83, 0.91 and 0.95 for our coexistence simulations ($w_{\rm He}^\text{bulk}=0.8$, 2.8, 16.6, 28.5 or 44.4 wt\%; Table \ref{tab:coexistence}).

\begin{figure*}[ht!]
\centering
\includegraphics[width=\textwidth,trim=0 5 0 0,clip]{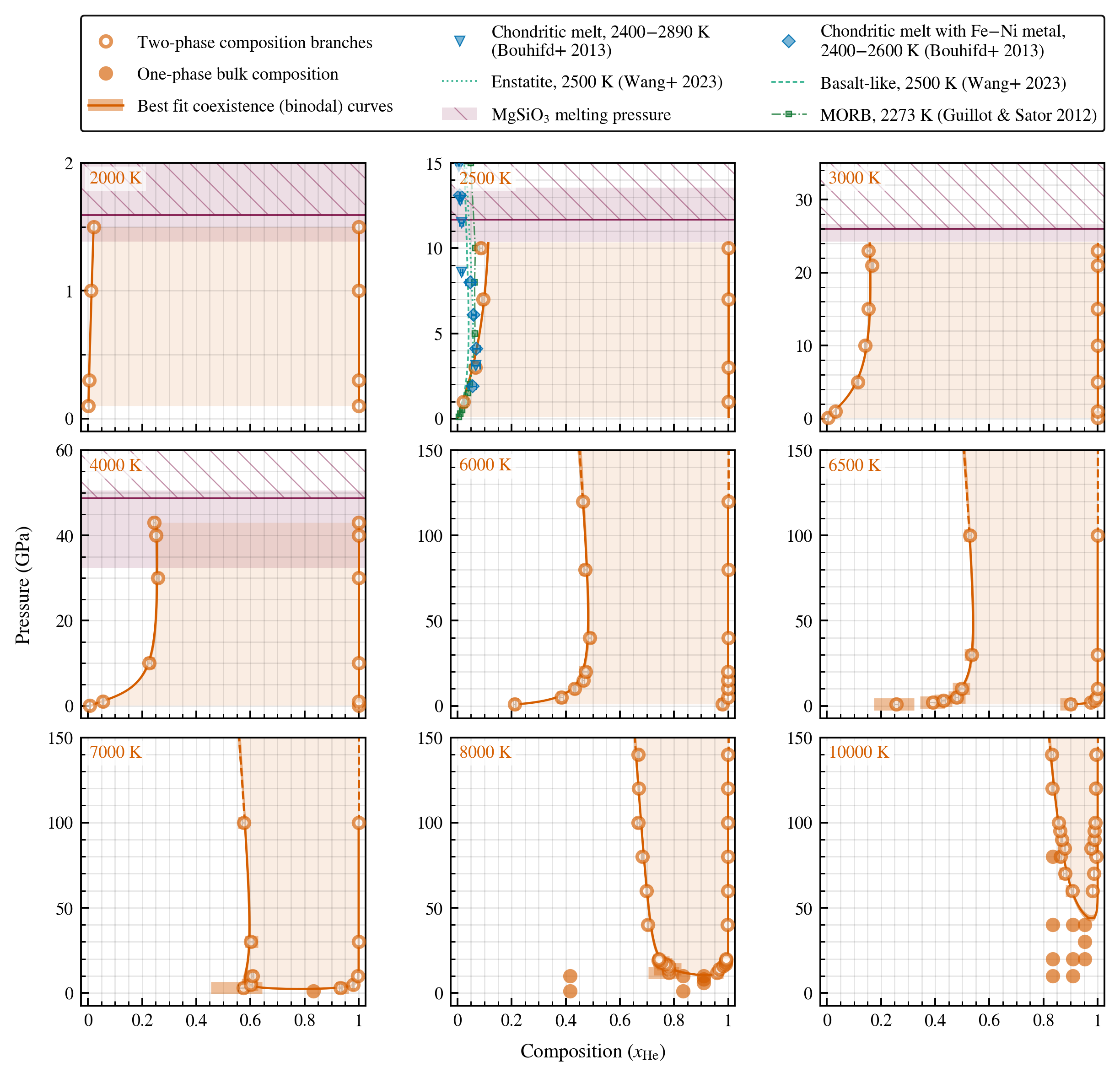}
\caption{Compositions of the coexisting phases against pressure from 2000 to 10,000 K. Open circles are the compositions $x_{\rm He}$ of the silicate-rich and helium-rich phases of simulations that show phase separation, and filled circles the bulk compositions of simulations that stay one phase. Translucent bars are the $2\sigma$ thermal fluctuation across time, and thin bars the $2\sigma$ standard error of the mean. Curves are the coexistence (binodal) curves of a global excess Gibbs-energy surface fitted to our simulations (Appendix \ref{app:model}), dashed beyond the highest sampled pressures. The darker band along each curve is its $2\sigma$ range, and the light fill the two-phase region of the phase diagram. At 2000-4000 K, the horizontal pink lines and their $2\sigma$ band correspond to the melting conditions of MgSiO$_3$, with the solid regime hatched. The 2500 K panel adds experimental measurements of He dissolution in molten chondritic silicate without and with Fe-Ni metal \citep{bouhifd2013a}, and calculations for enstatite and basalt-like melt \citep{wang2023a} and MORB \citep{guillotsator2012a}, converted to $x_{\rm He}$ per nominal MgSiO$_3$ formula unit. The experiments are uncertain by $\pm200$ K in temperature, and their nominal pressures may be underestimated by a few GPa. These results show that the helium content of the silicate-rich phase rises steeply with temperature, and at 7000 K and above, the mixtures become completely miscible at low pressures.
}
\label{fig:coexistence} 
\end{figure*}

As demonstrated below, at a given temperature and pressure, the outcome of such simulations depends on this bulk composition. At a given $(T,P,x_{\rm He}^{\rm bulk})$, a helium and MgSiO$_3$ mixture is either stable as a single homogeneous fluid or separates into a silicate-rich and a helium-rich phase. The range of compositions between these coexisting phases is referred to as the miscibility gap. The helium content of the corresponding silicate-rich phase is the solubility of helium, the most that the magma can hold before a helium-rich fluid appears. These coexisting compositions, followed over temperature and pressure, trace the coexistence (binodal) surface that encloses the two-phase stability region of this mixture (Figure \ref{fig:coexistence}). 

\begin{figure*}[ht!]
\centering
\includegraphics[width=\textwidth,trim=0 5 0 0,clip]{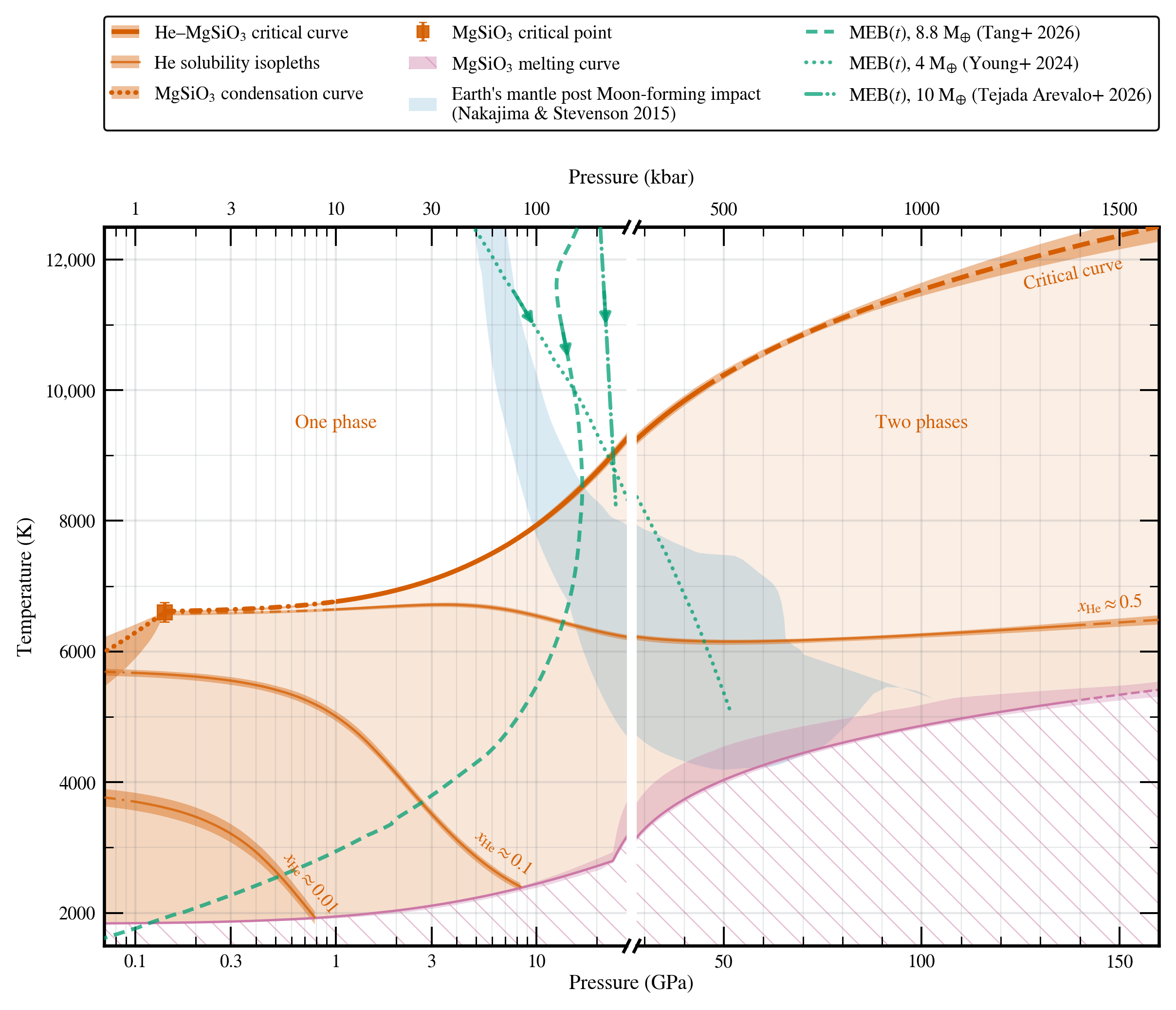}
\caption{Phase diagram of the He-MgSiO$_3$ system. In the orange shaded region the system can separate into silicate-rich and helium-rich phases, and above the thick orange critical curve the components are stable as one homogeneous fluid. Beyond our simulations the critical curve is dashed above 10,000 K and, like the isopleths, dash-dotted at low pressure, where it is anchored at the critical point of MgSiO$_3$ (square, $6600\pm150$ K at 0.14 GPa; \citealt{xiao2018a}). The orange dotted curve ending there is the condensation curve of MgSiO$_3$, which bounds the two-phase region at low pressure. The thin orange curves are isopleths that mark where the silicate-rich phase holds $x_{\rm He}=0.5$, 0.1 and 0.01, as a mantle would if it dissolved all the helium of a solar-composition envelope of mass fraction $f_{\rm H+He}=10\%$, 1\% and 0.1\%. The melting curve of MgSiO$_3$ is denoted in pink, with the band denoting its 2$\sigma$ uncertainty, and with the solid regime hatched. Green lines follow the mantle-envelope boundary (MEB) of a 4-Earth-mass sub-Neptune (equilibrium temperature $T_{\rm eq}=1000$ K, dotted; \citealt{young2024a}), a 10-Earth-mass sub-Neptune evolving to 10 Gyr ($T_{\rm eq}=400$ K, dash-dotted; \citealt{tejada2026a}) and a planet that loses its envelope over about 5 Gyr to become an 8.8-Earth-mass super-Earth (300 times the Earth's flux, dashed; \citealt{tang2026b}). Each MEB starts at about 13,000-15,000 K, with arrows in the direction of time. The blue region spans three models of the Earth's mantle after the Moon-forming impact \citep{nakajima2015a}. Bands denote $2\sigma$ uncertainty, and pressure is linear above 28 GPa. This figure suggests that helium may have been completely miscible with the magma oceans of planets with Earth-like rocky interiors early in their lives, as all three MEBs start above the critical curve, and only cross it or the $x_{\rm He}\approx0.5$ isopleth after millions to billions of years.
}
\label{fig:phase} 
\end{figure*}

The locus of temperatures and pressures where the two coexisting phases become identical and beyond which helium and MgSiO$_3$ mix in all proportions is the critical curve. Because helium is far more volatile than silicate, this curve likely emanates from the critical point of MgSiO$_3$ \citep[e.g.,][]{vankonynenburg1980a,seward1981a}. Below the critical point of pure MgSiO$_3$, the two should be completely miscible at pressures below the silicate condensation curve (liquid-vapor phase boundary), where silicate is vapor. A projection of the coexistence surface in the temperature-pressure phase space is thus likely bounded by this condensation curve below the critical point of pure MgSiO$_3$ and by the critical curve at higher temperatures and pressures (Figure \ref{fig:phase}). These two curves separate the region where helium-silicate mixtures always form one phase from the region where they can separate into two.

\subsection{Helium solubility at low temperatures}\label{sec:trend}

We find that the solubility of helium, its content in the silicate-rich phase at coexistence, typically rises steeply with temperature across all pressures investigated  (Figure \ref{fig:coexistence}). At 1 GPa, it increases about twenty-fold, from $x_{\rm He}=0.012$ (0.05 wt\%) at 2000 K to 0.21 (1.1 wt\%) at 6000 K, and at 10 GPa it reaches 0.43 (3.0 wt\%) at 6000 K. From 2000 to 4000 K the rise is approximately Arrhenius, as expected for an inert atom that dissolves into cavities, whose free energy of formation falls as the liquid expands and its thermal motions grow \citep[e.g.,][]{guillotsator2012a}. Above 4000 K, however, the solubility rises faster than this law — a reflection of how the silicate network begins to break down with increasing temperature, changing the He solubility mechanism (Section \ref{sec:mechanism}).

Pressure also typically raises the solubility as it pushes more helium atoms into cavities of the silicate network: about thirty- to forty-fold at 4000 K from 0.1 to 10 GPa, but only up to a broad maximum, which lies at 21 GPa at 3000 K and at 30-40 GPa at 4000-6000 K. The solubility at this maximum rises with temperature, from $x_{\rm He}=0.17$ (0.8 wt\%) at 3000 K to 0.49 (3.7 wt\%) at 6000 K.

At about 2500 K, as shown in Figure \ref{fig:coexistence}, our solubilities generally agree with earlier experiments of \citet{bouhifd2013a}, MLP-based thermodynamic integration calculations of \citet{wang2023a} and empirical potential calculations of \citet{guillotsator2012a}. For instance, at 3 GPa we find 0.28 wt\%, against 0.29 wt\% measured in chondritic melt at 3.1 GPa \citep{bouhifd2013a} and about 0.24 wt\% calculated with empirical potentials for basaltic melt at 2273 K \citep{guillotsator2012a}, and at 1 GPa our 0.09 wt\% compares well with 0.11 wt\% calculated for enstatite liquid \citep{wang2023a}. All of these rise to a few tenths of a weight percent by 3-5 GPa but differ at higher pressure. The calculated solubilities pass through a maximum and then decline gradually, by 20\% between 5 and 10 GPa in enstatite liquid \citep{wang2023a}. Our isotherm also declines, by 10\% between 7 and 10 GPa, although the two differ in solubility by $\sim$0.1-0.2 wt\%. This discrepancy may be due to \citet{wang2023a} using PBEsol exchange-correlation functional \citep{perdew2008a} whereas we use the more advanced r$^2$SCAN meta-GGA functional \citep{sun2015a,furness2020a}. The solubility measured by \citet{bouhifd2013a}, however, drops several-fold near 8-9 GPa, from 0.20-0.30 wt\% to 0.02-0.07 wt\% up to 17 GPa. \citet{bouhifd2013a} find this drop at the same pressure as for argon, which, as they note, is not what the compression of void space in the melt would give. \citet{wang2023a} thus suggest that samples recovered from such experiments may already have been partly degassed on quench.

Near 1 bar, basaltic melts dissolve $(4.7$-$8.6)\times10^{-4}$\,cm$^3$\,STP\,g$^{-1}$\,bar$^{-1}$ of helium at 1573-1773 K \citep{jambon1986a,lux1987a}, comparable but slightly more than our $(4.0\pm1.1)\times10^{-4}$ at 2000 K and 0.1 GPa, as expected in less polymerized melts \citep{lux1987a,paonita2005a,iaconomarziano2010a}. Because the solubility depends on melt structure, both it and the critical curve may shift in natural magma oceans with FeO and other oxides that MgSiO$_3$ lacks.

\subsection{Complete miscibility and the phase diagram}\label{sec:miscibility}

Helium and MgSiO$_3$ appear to cease separating into two phases once the system is heated past the silicate's critical temperature, of around 6600 K \citep{xiao2018a,xu2024a}. At 6500 K and below, they form two phases at every pressure we sampled, i.e., 0.1 GPa and higher up to 4000 K and 1 GPa and higher at 6000-6500 K. At 7000 K and above, by contrast, every composition we simulated is one phase at low pressures: up to 1, 10 and 40 GPa at 7000, 8000 and 10,000 K, respectively (Figures \ref{fig:setup} and \ref{fig:coexistence}). With increasing pressure, however, helium-rich mixtures separate again. Still, the coexisting phases hold far more helium than at lower temperatures. Even up to high pressures of $\sim$ 100 GPa, the silicate-rich phase has $x_{\rm He}$ of 0.57-0.61 (5.1-5.8 wt\%) at 7000 K, 0.67-0.78 (7.4-12.5 wt\%) at 8000 K, and 0.86-0.91 (19.1-28.1 wt\%) at 10,000 K. $x_{\rm He}$ ranges from approximately 0.93 to above 0.99 in the helium-rich phase.

These one-phase and two-phase states constrain the critical curve of the helium-MgSiO$_3$ system as shown in Figure \ref{fig:phase}. This critical curve is a component of the global coexistence (binodal) surface fit to the phase diagram of this system, for which we leverage an asymmetric (subregular) solution model whose mixing parameters depend on temperature and pressure (Appendix \ref{app:model}). The resulting critical curve lies at 2.4, 10.7 and 44 GPa at 7000, 8000 and 10,000 K, respectively, and marks the temperatures above which the model predicts one phase at all compositions. As discussed in Section \ref{sec:setup}, the critical curve likely emanates from the critical point of pure MgSiO$_3$, as for the H$_2$O-H$_2$ system from that of pure water \citep{seward1981a}, and the fit is thus anchored at it \citep{xiao2018a}. The fitted critical curve and the coexistence surface are an extrapolation beyond the conditions we examine.

While the helium-rich phase is nearly pure helium in mole fraction, silicates begin to dominate the mass at low pressures (Figure \ref{fig:elemental}). For instance, even at 6000 K and 1 GPa, the coexisting helium-rich phase carries silicate species making up about half of its mass. At 10,000 K, silicate still makes up about a third of its mass at 60 to 85 GPa. As found previously, silicate vaporizes incongruently, its vapor being typically richer in O than Mg and Si \citep[e.g.,][]{xiao2018a}. We observe this to be true in the helium-rich phase across the majority of pressures investigated. In addition, we observe that pairs of O atoms at the bond length of O$_2$ become increasingly common at 6000 K and higher. On the other hand, while at low pressures Si is more abundant than Mg in the helium-rich phase, this reverses at pressures over $\sim$ 30 GPa (Figure \ref{fig:elemental}). Still, higher temperatures lead to a more congruent vaporization of the silicate.

\subsection{Thermodynamics of mixing}\label{sec:mechanism}

Dissolving helium in silicate is endothermic. At temperatures between 2000 and 4000 K, we find that an Arrhenius law fits well to the solubility. This yields an apparent enthalpy of solution of 45, 53 and 60 kJ\,mol$^{-1}$ at 0.1, 1 and 10 GPa, respectively (Appendix \ref{app:model}). While this enthalpy is nearly constant at these low temperatures, this breaks down above 4000 K, and a larger heat of solution makes the solubility rise faster with temperature. Part of this growth reflects the approach to complete miscibility, and the partial radial distribution functions suggest another part. Our radial distribution functions show how, for instance at 1 GPa, the first solvation shell of oxygen atoms around dissolved helium, at 2.5-2.6 \AA{} as in other silicate melts \citep{guillotsator2012a}, weakens steadily from 2000 K and is no longer distinct at 6000 K. This suggests that while at low temperatures, helium solubility in magma oceans can be attributed to helium atoms sitting in cavities (interstitial sites) of the silicate network, this solubility mechanism changes as temperature increases. Over the same temperatures the Si-O bonds persist while the order between neighboring silicon atoms fades, the Si-Si peak near 3.05 \AA{} falling from about 10 times the minimum beyond it at 2500 K to $\sim$2 at 6000 K. The silicate keeps its bonds but loses its network and tends to depolymerize as the temperature increases, though increasing pressure delays this.

The energetics of the one-phase mixtures show what drives mixing (Appendix \ref{app:mixing}). At 8000 K and 6 GPa and at 10,000 K and 6 and 20 GPa, mixing raises the enthalpy by 30-75 kJ\,mol$^{-1}$ at the four compositions we sampled, so that, as in the dilute solutions, helium and MgSiO$_3$ mix at a cost in enthalpy and mixing is favored by heating. The entropy of mixing outweighs this cost, with $T\Delta S_{\rm mix}$ 1.6-2.3 times the enthalpy of mixing, so that the Gibbs energy of mixing is negative in all twelve mixtures. Whether a miscibility gap exists, however, is decided not by the sign of $\Delta G_{\rm mix}$ but by its curvature in composition. The positive enthalpy of mixing, almost all of it internal energy rather than pressure-volume work, lowers this curvature. The entropy of mixing raises it, more so the hotter the mixture, and pressure changes it at the rate of the curvature of the volume of mixing. On the helium-rich side that volume peaks near $x_{\rm He}=0.9$, at $+0.18$ to $+1.09$ cm$^3$\,mol$^{-1}$, and falls to zero at pure helium, so there it curves downward. A silicate unit dispersed in dense helium takes up more room than in its own liquid, and compression penalizes that room. Compression therefore favors two phases at helium-rich compositions and heating removes them, consistent with the rise of the separation pressure with temperature in the coexistence simulations (Section \ref{sec:miscibility}).

\section{Discussion}\label{sec:discussion}\nobreak

Our results delineate where helium and molten silicate separate and where they mix in all proportions (Figure \ref{fig:phase}). These findings have important implications for understanding the evolution of the most common category of planets yet observed, super-Earths and sub-Neptunes. These planets likely accrete primordial envelopes dominated by hydrogen and helium, which are then partly or completely lost over time, or retained to their present age. The conditions deep in their envelopes and interiors can be so extreme, especially when the planets are young, that current models \citep[e.g.,][]{young2024a,tang2026b,tejada2026a} place their mantle-envelope boundaries well above the critical curves of both helium and hydrogen with silicate \citep{gilmore2026a}. How much helium a magma ocean holds and when it releases it then depends on these phase relations and a planet's thermal history, with observational consequences for the H/He ratio of its atmosphere.

\subsection{Sub-Neptunes, super-Earths and the early Earth}\label{sec:planets}

Recent studies have modeled the mantle-envelope boundary (MEB) of super-Earths and sub-Neptunes at their birth at up to 15,000 K or more and several to tens of GPa \citep[e.g.,][]{tang2026b,young2024a,tejada2026a}. Figure \ref{fig:phase} shows three such MEB tracks that span 4 to 10 Earth masses at equilibrium temperatures of $\sim$ 400 to 1200 K \citep{tang2026b,tejada2026a,young2024a}. One of these includes atmospheric loss and evolves to become a super-Earth \citep{tang2026b}. Since these tracks were computed without our phase relations, and with different treatments of mass loss and of heat transport across the boundary, the comparison is not self-consistent but helps highlight the key implications of our findings. Their starting states lie well above the critical curve (Figure \ref{fig:phase}), where there is no thermodynamic limit on how much helium may dissolve into silicate since the two are stable as one homogeneous fluid. 

Such planets may have Earth-like rocky interiors \citep[e.g.,][]{gupta2019a,rogers2015a,rogers2023a} with a silicate mantle of roughly two-thirds their mass and the rest a metallic core, as assumed for these three tracks \citep[][]{tang2026b,young2024a,tejada2026a}; see also \citep{luo2026a}. If a well-mixed silicate mantle dissolved all the helium of an envelope of mass fraction $f_{\rm H+He}$, with helium at its solar mass fraction of 0.27, it would hold $x_{\rm He}\approx 0.5$, 0.1 and 0.01 ($\sim$4, 0.4 and 0.04 wt\%) for $f_{\rm H+He}=10\%$, 1\% and 0.1\%, respectively. Figure \ref{fig:phase} marks the corresponding isopleths. A planet carrying 10\% of its mass in H and He dissolved in the mantle will need its MEB to cool below the $x_{\rm He}\approx 0.5$ isopleth for its He to begin exsolving into the overlying envelope. These isopleths are however for pure helium, whereas in a planet the uptake is set by helium's fugacity in its mixture with hydrogen, which requires understanding their multi-component system with silicate.

A well-mixed mantle undergoing secular cooling will likely saturate first at its cooler, lower-pressure outer boundary, the MEB, because the isopleths are flat or fall with pressure while the mantle is hotter at depth. Once the mantle is saturated, helium would begin exsolving into the planet's envelope. Along the track of \citet{tang2026b}, the MEB crosses the critical curve after about 16 Myr. The mantle then saturates near 6400 K, at about 110 Myr, for $f_{\rm H+He}=10\%$ and near 3700 K, about 1.7 Gyr, for $f_{\rm H+He}=1\%$. The MEB from \citet{tejada2026a}, by contrast, stays above the critical curve for nearly 7 Gyr and reaches neither isopleth within 10 Gyr. This implies that if the mantles of such planets efficiently sequester primordial gases such as helium during their formation \citep[e.g.,][]{chachan2018a}, these mantles could continue exsolving helium over millions to billions of years, independent of the models, though the timescales depend on model assumptions. A planet stripped while its MEB is above the isopleth of its helium content may keep this helium, if the envelope is lost faster than the mantle degasses or the deep mantle stays unmixed. A solid crust could then confine its release to volcanism or plate tectonics.

Giant impacts may also heat parts of the mantle into this regime of complete miscibility \citep{lock2017a,nakajima2015a}. Models of the Earth's mantle one to two days after the Moon-forming impact \citep{nakajima2015a} span the critical curve (Figure \ref{fig:phase}). Earlier, embryo magma oceans at about 2000-2500 K beneath nebular envelopes \citep{young2023a,olson2022a} could have dissolved far more helium than the trace the Earth holds today \citep{olson2022a}. At 2000-2500 K, however, our simulations give a partition coefficient $K_{\rm D}$, the ratio of the helium mole fractions in the silicate-rich and helium-rich phases, of only $\sim(2-3)\times10^{-3}$ at 0.1 GPa, proportional to pressure (Figure \ref{fig:partition}). At equilibrium with a hydrogen-helium atmosphere (mean molar mass 2.3 g\,mol$^{-1}$), a fully molten Earth mantle would thus hold only about 3-5\% of the helium. Ingassing followed by repeated atmospheric loss and outgassing \citep{tucker2014a} could therefore strip the interior of most of its primordial helium, as long as convection keeps the melt in exchange with the gas.

\begin{figure*}[ht!]
\centering
\includegraphics[width=\textwidth,trim=0 5 0 0,clip]{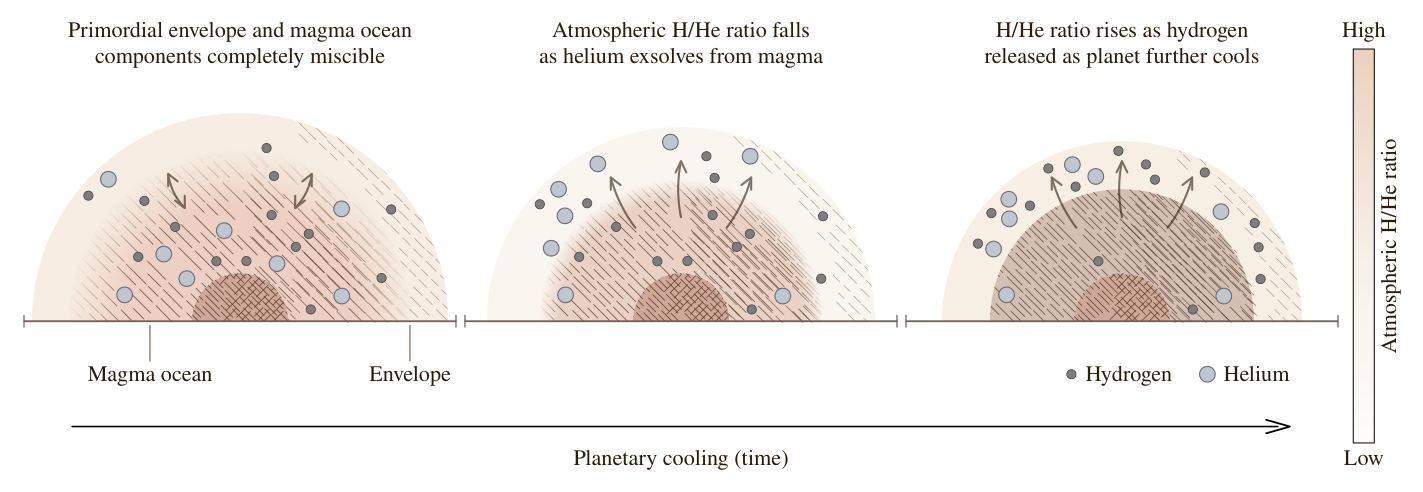}
\caption{Illustration of a potential scenario for how a cooling planet's atmospheric H/He ratio may evolve, if helium separates from the magma ocean before hydrogen given helium's higher miscibility temperatures (Section \ref{sec: He_vs_H}). Left: the hot magma ocean mixes completely with both gases. Middle: helium exsolves first, and the H/He ratio of the atmosphere falls. Right: hydrogen is released on further cooling, and the ratio rises again. The color of each envelope shows its H/He ratio on the scale at right. The planetary structures and the color scale are qualitative. Changes in the atmosphere's H/He ratio due to fractionation during atmosphere loss or partitioning into the metallic core are not considered. The proposed exsolution sequence may further depend on the hydrogen-helium-silicate system.}
\label{fig:schematic}
\end{figure*}

\subsection{Helium versus hydrogen in magma oceans}\label{sec: He_vs_H}

Hydrogen and helium both mix with silicate, but their miscibility changes with pressure in opposite directions. Hydrogen, which reacts with silicate, mixes above a temperature that falls from about 3500 K at 2 GPa to 2600 K at 10 GPa \citep{gilmore2026a}. For helium, which is chemically inert, the temperature of complete miscibility instead rises with pressure, from about 7000 K at 2 GPa to 10,000 K at 40 GPa. This rise is consistent with compression opposing mixing on the helium-rich side (Section \ref{sec:mechanism}).

Dissolving either gas in the magma ocean stores heat, because both dissolve endothermically, with a positive enthalpy of mixing (Section \ref{sec:mechanism}; \citealt{gilmore2026a}). Exsolution, in turn, would return this heat and may thus slow the planet's cooling, much as demixing has been proposed to do in Neptune and Saturn \citep{bailey2021a,stevenson1977a,stevenson1977b}. Quantifying this requires the enthalpy of the mixture across the coexistence region, because the heat of exsolution must vanish at the critical curve, where the two phases become identical. We leave this for future work. Gas dissolved during accretion also enables the accretion of more nebular gas \citep[e.g.,][]{chachan2018a,kite2019b}.

\subsection{Helium in exoplanet atmospheres}

Exsolution could make the interior a source of helium, as of hydrogen \citep{rogers2026a,gupta2025b,chachan2018a}, while the envelope is lost to atmospheric escape \citep[e.g.,][]{lopez2013a,owen2017a,howe2015a,ginzburg2018a,gupta2019a,owen2024a,misener2026a,tang2025b}. Current global chemical equilibrium or mantle dissolution models rest on solubilities calibrated at low temperatures and pressures, as do some models that predict helium-poor secondary atmospheres \citep{kobayashi2026a,tang2026b,gupta2025b}. These models find a few tenths of a weight percent of helium dissolved, up to an order of magnitude lower than we find at even 6000 K. 

Consequently, exchange with the interior could change the abundance of helium and the H/He ratio of the primordial envelope as a planet cools, even without atmosphere loss. Figure \ref{fig:schematic} presents a potential scenario. Consider a planet that, during its formation, sequesters significant hydrogen and helium inventories in its mantle that underlies a primordial envelope. Both gases would exsolve as the planet cools after the protoplanetary disk disperses, because cooler silicate melt holds less of them (Figures \ref{fig:phase} and \ref{fig:solfits}; \citealt{gilmore2026a}). Helium, whose coexistence surface with the silicate lies a few thousand kelvin above that of the hydrogen-silicate system, would exsolve first and lower the primordial envelope's H/He ratio. But eventually, the ratio should begin to rise once the magma ocean cools enough for hydrogen to separate as well \citep{gilmore2026a}.

The H/He ratio of sub-Neptune atmospheres has also been theorized to evolve as hydrogen is preferentially lost to space \citep{hu2015a,malsky2023a,lammer2025a} or sequestered into the interior \citep{gupta2025b,tang2026b}. Several ongoing and future surveys plan to map the He 1083 nm and Lyman-$\alpha$ absorption features across the sub-Neptune population \citep[e.g.,][]{vissapragada2024a,loyd2024a}. Variations of the inferred helium-abundance or detectability, or of the H/He ratio, with planet mass, age, and equilibrium temperature could be diagnostic of atmosphere-interior interactions. Both features, however, probe the upper atmosphere and escaping gas. Their quantitative interpretation will thus require joint modeling of atmospheric escape together with atmosphere-interior exchange, including interaction with the core, and thermal evolution involving latent heat.

\section{Conclusions}\label{sec:conclusions}

We investigate the interaction of helium with silicate across 2000 to 10,000 K and 0.1 to 140 GPa. MgSiO$_3$ composition is assumed as representative of the silicate magma ocean of planets with Earth-like interiors. We find that the solubility of helium in fluid MgSiO$_3$ rises steeply with temperature, especially above 4000 K. Its dissolution is therefore endothermic. With pressure, the solubility rises only to a broad maximum. Even at 6000 K, the magma could hold up to an order of magnitude more helium than current evolution models obtain from low-temperature solubilities. Although helium is a noble gas, it can become completely miscible with silicate above a critical curve that likely starts at the critical point of pure MgSiO$_3$. A gain in entropy favors this mixing at these extreme conditions. Compression, however, can separate helium-rich mixtures again, so that in this binary system the temperature of complete miscibility rises with pressure, unlike that of hydrogen, which falls \citep{gilmore2026a}.

The evolution models we compare with, which lack these phase relations and physical insights, start the mantle-envelope boundaries (MEBs) of young sub-Neptunes and super-Earths above the critical curve, where the magma ocean can dissolve helium without a thermodynamic limit. Eventually, this magma may release helium once the MEB cools below the isopleth of its helium content, after about 0.1 Gyr for a 10\% envelope or not even within 10 billion years depending on the published models. Because the helium-silicate coexistence surface lies a few thousand kelvin above that of hydrogen, if enough helium is dissolved, it may leave the magma ocean before hydrogen and lead to a decrease in the H/He ratio of the overlying primordial atmosphere. Hydrogen exsolving on further planetary cooling may then raise the ratio again. 

Coupling with processes such as atmosphere loss, crust formation, volcanism, and interaction with the core may make this scenario more complex. Nevertheless, together with recent studies of hydrogen with the silicate mantle and the metallic core \citep[e.g.,][]{gilmore2026a,caracas2026a,gupta2025b}, these results suggest that young planets begin with their volatiles shared between envelope and interior. These volatiles may then gradually exsolve from the magma and influence the atmospheric composition, structure and thermal evolution of planets. Because helium is chemically inert, it may be a key observational diagnostic of the degree of atmosphere-interior interaction, though further work is needed to couple these new insights with modeling of other planetary processes.

\section*{Acknowledgments}
A.G. is grateful to Adam Burrows and Roberto Car for helpful discussions and insights. A.G. acknowledges support from the Heising-Simons Foundation through the 51 Pegasi b Fellowship (grant \#2023-4299), and from Princeton University through the Harry H. Hess Fellowship and the Future Faculty in Physical Sciences Fellowship. A.G. also acknowledges support from the National Aeronautics and Space Administration (NASA) under grant HST-GO-17804.011-A and from the Center for Matter at Atomic Pressures (CMAP), a National Science Foundation (NSF) Physics Frontier Center under Award PHY-2020249. J.D. acknowledges support from the NASA Award No. 80NSSC25K7118.

This research used both the DeltaAI advanced computing and data resource, which is supported by the National Science Foundation (award OAC 2320345) and the State of Illinois, and the Delta advanced computing and data resource, which is supported by the National Science Foundation (award OAC 2005572) and the State of Illinois. Delta and DeltaAI are joint efforts of the University of Illinois Urbana-Champaign and its National Center for Supercomputing Applications. Access to Delta CPU and GPU resources and DeltaAI was provided through allocation PHY260117 from the Advanced Cyberinfrastructure Coordination Ecosystem: Services \& Support (ACCESS) program, which is supported by U.S. National Science Foundation grants \#2138259, \#2138286, \#2138307, \#2137603, and \#2138296. A substantial portion of this work was performed using the Princeton Research Computing resources at Princeton University. Princeton Research Computing is a consortium of groups including the Princeton Institute for Computational Science and Engineering (PICSciE) and Research Computing at Princeton University.


\software{VASP \citep[v6.6.0;][]{kresse1996a,kresse1999a}, DeePMD-kit \citep[v3.2.0;][]{wang2018a,Zeng2023a,Zeng2025a}, LAMMPS \citep{thompson2022a}, PLUMED \citep{tribello2014a,Bonomi2009a,Bonomi2019a}, ASAP \citep[modified;][]{cheng2020a}, pytim \citep{sega2018a}, NumPy \citep{harris2020a}, Matplotlib \citep{hunter2007a} and Anthropic's Claude (Opus 5.5; Fable 5.2).}

\newpage
\phantom{.}
\newpage

\appendix
\makeatletter\@addtoreset{equation}{section}\makeatother

\section{Computation}\label{app:methods}
\subsection{Building a machine-learning inter-atomic potential}

We study the helium-MgSiO$_3$ system with molecular dynamics driven by a machine-learning inter-atomic potential (MLP) that is trained on density functional theory (DFT) calculations. A potential of this kind is reliable only for atomic arrangements like those it was trained on, and those that matter here, in mixtures and at interfaces, are not known in advance. Therefore, building on the legacy of studies such as \citet{ZhangYuzhi2020a} and \citet{deng2023b}, we leverage ALCHEMY \citep{gupta2026a}, which automates the iterative building of an MLP for a physical system and the underlying training set. It repeats four phases: training a potential on the DFT data gathered so far, exploring the system's configuration space by machine-learning accelerated molecular dynamics, selecting configurations from these simulations to improve the MLP's understanding of the system, and labeling these configurations with DFT.

In the training phase, we use the DPA-4c descriptor of DeePMD-kit \citep[version 3.2.0;][]{wang2018a,Zeng2023a,Zeng2025a}, a compact member of the DPA-4 family \citep{li2026a}. For atomic positions $\mathbf{R}$ and electronic temperature $T_{\rm e}$, the potential represents the electronic free energy as a sum of atomic contributions, $F_{\rm el}(\mathbf{R},T_{\rm e})=\sum_i\varepsilon(\mathcal{D}_i,T_{\rm e})$. A fitting network gives each contribution from a descriptor $\mathcal{D}_i$ of the neighbors of atom $i$ within $r_{\rm c}=6$ \AA{}. Because this network also takes $T_{\rm e}$ as an input, one potential covers the whole temperature range. The descriptor combines learned functions of the distances to the neighbors with their directions up to angular order $l=2$, and does not change when the configuration is rotated. Each angular order is recorded several times, each time with a different learned weighting of the neighbors by distance and species, called a channel. There are 32 channels at $l=0$, 8 at $l=1$ and 4 at $l=2$. The learned distance functions are built on 16 Bessel functions. Four radial modes add further distance profiles, which each pair of species mixes in its own proportions. They let the shape of the distance dependence, and not only its strength, differ between pairs such as Si-O and He-He. The fitting network has three hidden layers of 192 neurons with SiLU activation. We train the potential on electronic free energies, forces and virials with the HybridMuon optimizer \citep{li2026a,liu2025a}. The training runs for 1,000,000 steps on batches of 16 configurations. Every 10,000 steps we lower the learning rate $\gamma$ exponentially from $\gamma_0=10^{-3}$ toward $5\times10^{-8}$. Training minimizes a weighted sum of the mean squared errors in the electronic free energy, forces and virial. Each loss weight follows $p=p_\infty+(p_0-p_\infty)\gamma/\gamma_0$, where $p_0$ is its starting value and $p_\infty$ its limiting value. The free-energy, force and virial weights start at 0.04, 1000 and 0.04 and approach 2, 1 and 2, respectively. The forces thus guide the training at first, and the energies and virials gain weight toward its end.

This is followed by the exploration phase where the latest potential, trained on all data gathered so far, drives molecular dynamics with LAMMPS \citep{thompson2022a} of 360-atom cells at ten compositions from pure MgSiO$_3$ to pure helium, in temperature-pressure regimes that span 1600-12,000 K and 0.05-180 GPa. Cells with both components start as a slab of MgSiO$_3$ against one of helium. The runs either ramp temperature and pressure in the isothermal-isobaric ensemble or use variationally enhanced sampling \citep{valsson2014a} with PLUMED \citep{tribello2014a,Bonomi2009a,Bonomi2019a}, in which a bias on the potential energy, the volume and a ratio of coordination numbers that distinguishes mixed from separated states drives the system between the two \citep{piaggi2019a,piaggi2019b}, through interfaces and mixtures that unbiased simulations at a single state would visit only rarely. Each simulation runs for 0.2-0.5 ns with a time step of 0.25-0.5 fs, amounting to a total of 0.84 $\mu$s of trajectories.

From each exploration trajectory, we select mutually dissimilar configurations by farthest-point sampling of their SOAP descriptors \citep[e.g.,][]{bartok2013a,cheng2020a}. We label them with DFT and add to the training set those on which the current MLP's relative error lies within a threshold range. The lower threshold follows from the required accuracy and adapts to the errors of the previous iteration. The upper limit of 200 eV\,\AA$^{-1}$ on the DFT force on any atom helps exclude unphysical configurations. A composition in a regime is retired once $<$10\% of its new labels exceed the lower threshold. After 21 iterations the final training set consists of 22,149 configurations containing 6,445,679 atoms.

For labeling of the selected 360-atom configurations, i.e., the electronic structure calculations based on DFT to determine their reference energies, forces and virials, we leverage the Vienna \textit{ab initio} Simulation Package \citep{kresse1993a,kresse1996a,kresse1996b,kresse1999a} with the projector-augmented-wave (PAW) method \citep{blochl1994a}. Mg, Si, O and He have valence configurations of 2p$^6$3s$^2$, 3s$^2$3p$^2$, 2s$^2$2p$^4$ and 1s$^2$, with PAW core radii of 2.0, 1.9, 1.52 and 1.1 bohr. The exchange-correlation functional is the r$^2$SCAN meta-GGA \citep{furness2020a,sun2015a}. Unlike the widely used generalized gradient approximation functionals such as PBE \citep{perdew1996a}, which depend only on the electron density and its gradient, r$^2$SCAN also leverages the orbital kinetic energy density, enabling generally more accurate predictions for fluids and solids, including oxides and minerals \citep[e.g.,][]{kingsbury2022a,kothakonda2023a,zhong2026a,chattopadhyay2026a}. We include the non-spherical contributions to the gradient corrections inside the PAW spheres and evaluate the projection operators in real space. The plane-wave cutoff is 800 eV and the $k$-point spacing is 0.5 \AA$^{-1}$. We use finite-temperature DFT in Mermin's formulation \citep{mermin1965a}, with the electronic states occupied by the Fermi-Dirac distribution at the ionic temperature, assuming electrons and ions are in thermal equilibrium. The MLP is trained on the resulting free energies, which include the electronic entropy.

\textbf{Accuracy.} For 360-atom configurations, we find that the DFT energies, forces and pressures are converged to within 0.5 meV\,atom$^{-1}$, 13 meV\,\AA$^{-1}$ (RMS force) and 0.04 GPa of those at a plane-wave cutoff of 1200 eV or $k$-point spacing of 0.2 \AA$^{-1}$ (a $3\times3\times3$ grid). The final MLP has root-mean-square errors of 2.80 meV\,atom$^{-1}$ in energy, 0.146 eV\,\AA$^{-1}$ in force and 0.11 GPa in stress, within the temperature-pressure-compositional regimes of the simulations (Figure \ref{fig:training}). We test the final MLP against DFT on 469 configurations, on which it was not trained (Figure \ref{fig:parity} a-c). This test set contains 168,840 atoms in total, and therefore 469 energies, 506,520 force components and 2814 stress components. The root-mean-square errors are 2.75 meV\,atom$^{-1}$, 0.163 eV\,\AA$^{-1}$ and 0.145 GPa. The MLP- and DFT-based molecular dynamics simulations also yield consistent radial distribution functions at 3000 K, 10 GPa and 6000 K, 10 GPa (Figure \ref{fig:parity} d, e).

\subsection{Phase coexistence method simulations}
\label{app:coexistence_method}

We follow the phase coexistence method as described in previous studies \citep{insixiengmay2025a,gilmore2026a,gupta2025a,gupta2026a,deng2023b,chang2024a}. Under this method, we use our MLP to equilibrate slabs of pure MgSiO$_3$ and of helium separately in the isothermal-isobaric (NPT) ensemble and join them along the long axis of the cell (Figure \ref{fig:setup}). The final two-phase systems contain 13,720-34,300 atoms, with 1372 or 2916 MgSiO$_3$ formula units, at $x_{\rm He}^{\rm bulk}$ of 0.17, 0.42, 0.83, 0.91 and 0.95. We follow each with molecular dynamics simulations leveraging the GPU-accelerated LAMMPS package \citep{thompson2022a} using a Nos\'e-Hoover thermostat and barostat \citep{nose1984a,hoover1985a,martyna1994a,shinoda2004a} with damping times of 10 and 100 fs, respectively, and hold the pressure constant only normal to the interface, as in a piston-driven experiment. The time step is 0.5 fs at 2000-4000 K, 0.25 fs at 6000 and 6500 K and 0.1 fs at 7000-10,000 K. The simulations run for roughly 1-5 ns until they reach thermal and compositional equilibrium. The values of the derived properties are based on analysis of the final 0.5 ns. The reported errors are $2\sigma$ and account for the correlation between frames \citep{flyvbjerg1989a}.

Simulations started from a homogeneous state, which we tested at 3000 and 4000 K, separated into two phases with consistent compositions of the silicate-rich and helium-rich phases to within $x \sim$0.01. Ten simulations spanning 320 to 109,760 atoms at 3000 K and 1 GPa, all at $x_{\rm He}^{\rm bulk}=0.83$, show that the partition coefficient of He between the silicate- and helium-rich phases is reasonably converged at the system sizes we simulate (Figure \ref{fig:parity} f).

We report simulations at temperatures above the melting curve of MgSiO$_3$. As a reference, we use the melting curve of MgSiO$_3$ based on constraints from solid and liquid runs and melting points with measured temperatures from static and shock experiments \citep[Figure \ref{fig:phase};][]{boyd1964a,presnall1990a,ito1992a,shen1995a,luo2004a,fratanduono2018a,pierru2022a,huff2026a}. These are fitted with a Simon-Glatzel law, $T_m=T_{\rm ref}\left[1+(P-P_{\rm ref})/a\right]^{1/c}$. For the low-pressure polymorphs it starts from the melting temperature at 1 bar, $T_{\rm ref}=T_0=1830$ K at $P_{\rm ref}\approx0$, with $a_{\rm L}=2.46$ GPa and $c_{\rm L}=5.60$. For bridgmanite it starts again from the pressure at which the slope changes, $P_{\rm ref}=P_{\rm t}=24$ GPa, and from $T_{\rm ref}=T_m(P_{\rm t})$, so that the curve is continuous, with $a_{\rm B}=4.56$ GPa and $c_{\rm B}=5.19$. Both $T_0$ and $P_{\rm t}$ are held fixed. We fit $a_{\rm L}$, $c_{\rm L}$, $a_{\rm B}$ and $c_{\rm B}$ by maximum likelihood to the experimental constraints. The condensation curve of MgSiO$_3$ in Figure \ref{fig:phase} is a three-term Wagner equation \citep{wagner1973a} fitted to vapor pressures of congruently vaporizing liquid MgSiO$_3$ from the NIST-JANAF tables at 2000-3000 K \citep{chase1998a}, of crystalline enstatite at 1823 K \citep{mysen1988a} and from the two-phase simulations of \citet{xiao2018a} at 4000-6500 K. It ends at their critical point, and its band spans 95\% of 3000 Monte Carlo refits.

\section{Phases and their compositions}\label{app:analysis}

\textbf{Distinguishing phases.} We classify each simulation as one-phase or two using multiple criteria, using three-dimensional and $z$-directional mass-density distributions of atoms. Firstly, each profile is split into two slabs at the density midway between its highest and lowest values. The difference $\Delta\rho$ between the mean densities of their central parts, divided by the thermal fluctuations $\delta\rho_{\rm th}$, is defined as the contrast ratio. $\delta\rho_{\rm th}$ is the standard deviation of $\rho(z)$ within those central parts about their own means, pooled over both slabs. Based on this, we compute the gap fraction $f_{\rm gap}=\langle\Theta(\Delta\rho/\delta\rho_{\rm th}-2)\rangle$, the fraction of frames whose contrast ratio exceeds 2, with $\Theta$ the unit step function and $\langle\cdot\rangle$ the average over frames. Two coexisting phases keep the same profile from one frame to the next, whereas the profile of one phase fluctuates randomly. We therefore compute the persistence $\Pi=\mathop{\rm median}\,r(\rho,\rho')$ of the profile, the median Pearson correlation $r$ of successive profiles $\rho$ and $\rho'$. A simulation is two-phase if $\Pi\ge0.8$ and $f_{\rm gap}\ge0.9$, and one-phase if $f_{\rm gap}<0.5$. Else, it is flagged indeterminate. 

Where two phases coexist, the local density across the cell clusters around two values, one for each phase, whereas in a single phase it clusters around one \citep[e.g.,][]{binder1981a,luo2026a}. For these remaining indeterminate cases, we fit two Gaussians, of means $\mu_i$ and standard deviations $\sigma_i$, to the distribution of the coarse-grained density field \citep{willard2010a}. From them we compute the bimodality statistic $D=|\mu_1-\mu_2|/[(\sigma_1^2+\sigma_2^2)/2]^{1/2}$, taking $D>2$ as two phases \citep[e.g.,][]{ashman1994a,muratov2010a}, and, as our own conservative choice, $D<1.5$ as one. As a final diagnostic, we also measure the uniformity of the composition along $z$ by the normalized inverse of the concentration-concentration structure factor $S_{CC}$ of \citet{bhatia1970a} at the smallest wavevector, $1/\tilde S_{CC}(k_{\min})=N\bar b(1-\bar b)/\langle|\sum_i(b_i-\bar b)\,e^{ik_{\min}z_i}|^2\rangle$, averaged over the analysis window. Here $b_i$ is 1 for a helium atom and 0 for the others, $\bar b$ the helium fraction of all atoms, $k_{\min}=2\pi/L_z$ for a cell of length $L_z$ and $N$ the number of atoms. The numerator is the value the denominator would take for atoms placed at random. It scales out the number of atoms and the composition, so that homogeneous simulations of different sizes and compositions can be compared. For two components, here helium and MgSiO$_3$, the measure at zero wavevector is proportional to the curvature of the Gibbs energy of mixing in composition \citep{bhatia1970a}. At our small but finite wavevector, it should therefore fall as a mixture approaches the limit of its stability. Across 7000-10,000 K, the measure has a mean and standard deviation of 0.17 and 0.15 over our homogeneous single-fluid simulations and of 0.0011 and 0.0014 over our simulations with coexisting phases, about two orders of magnitude lower. For each mixture composition that separates, the measure drops by a factor of 8 to 80 across the separation pressure, in each case the largest jump between neighboring pressures. The gap fraction and the contrast ratio change at the same step (Figure \ref{fig:indicators}).

\textbf{Phase compositions.} For systems with coexisting phases, we locate the Gibbs dividing surface using the coarse-grained mass density field, defined as
\begin{equation}
\tilde\rho(\mathbf{r})=\sum_i\frac{m_i}{(2\pi\alpha^2)^{3/2}}\exp\!\left(-\frac{|\mathbf{r}-\mathbf{r}_i|^2}{2\alpha^2}\right),\qquad \alpha=\max\!\left(2.5,\,2\sqrt{T/1000 {\rm K}}\right) {\rm \AA},
\label{eq:wc}
\end{equation}
where $m_i$ and $\mathbf{r}_i$ are the mass and position of atom $i$, following \citet{willard2010a} as implemented in a modified version of {pytim} \citep{sega2018a}. The isosurface of $\tilde\rho$ midway between the densities of the two bulk phases is a three-dimensional curved dividing surface. To this each atom has a signed distance $d$, and the density averaged as a function of $d$ is found to follow the expected hyperbolic tangent form \citep[e.g.,][]{widom1982a}
\begin{equation}
\rho(d)=\frac{\rho_{\rm s}+\rho_{\rm h}}{2}+\frac{\rho_{\rm s}-\rho_{\rm h}}{2}\tanh\frac{d}{\lambda},
\label{eq:tanh}
\end{equation}
where $\rho_{\rm s}$ and $\rho_{\rm h}$ are the densities of the silicate-rich and helium-rich phases and $\lambda$ is the width of the interface. An example of this fit is shown in Figure \ref{fig:setup}. Leaving out the atoms of the interface band, $|d|<\lambda$, we assign every other atom to the phase on its side and obtain $x_{\rm He}=\langle N_{\rm He}\rangle/(\langle N_{\rm He}\rangle+\langle N_{\rm Mg}\rangle)$, and likewise $w_{\rm He}$, from the atom counts of each phase averaged over the window. Because Equation (\ref{eq:wHe}) counts silicate by its magnesium atoms, it equals the elemental mass fraction of helium only where a phase holds magnesium, silicon and oxygen in the proportions of MgSiO$_3$. That holds closely in the silicate-rich phase but not for the silicate dissolved in the helium-rich phase near the critical curve (Figure \ref{fig:elemental}).

\section{Thermodynamic model}\label{app:model}

A single asymmetric (subregular) solution model describes all our coexistence curves \citep[e.g.,][]{thompson1967a,haselton1980a,saxena2012a,gupta2025a}. We treat the system as an effective binary in $x\equiv x_{\rm He}$ of Equation (\ref{eq:xHe}) and write the Gibbs energy of mixing per mole of helium atoms plus MgSiO$_3$ formula units as the sum of an ideal and an excess term,
\begin{equation}
\Delta G_{\rm mix}=RT\left[x\ln x+(1-x)\ln(1-x)\right]+x(1-x)\left(L_a+xL_b\right),
\label{eq:gmix}
\end{equation}
where $L_a$ is the interaction parameter for dilute helium ($x\to0$) and $L_a+L_b$ that for dilute silicate ($x\to1$), so that $L_b$ measures the asymmetry. To follow the coexistence curves and the critical pressure across our range of temperature and pressure, we let $L_a$ and $L_b$ depend on the reduced temperature $t=T/(1000 {\rm K})$ and on the pressure $P$ in GPa. The form of this dependence is guided by symbolic regression \citep[e.g.,][]{udrescu2020a} with {PySR} \citep{cranmer2023a}. We fix $L_a$ as a cubic and $L_b$ as a quadratic in $P$, and the search covers only how their seven coefficients depend on $t$. It scores candidate expressions by how well their common-tangent compositions match the simulated ones, using the likelihood given below, and weighs accuracy against complexity. We adopt, in kJ\,mol$^{-1}$,
\begin{align}
L_a&=A_1t(A_0-t)+(A_2t+A_3)P+(A_4t+A_5)P^2+A_6P^3,\label{eq:la}\\
L_b&=\exp(B_0-t)+B_2(B_1-t)P+(t+B_3)P^2.\label{eq:lb}
\end{align}
The model compositions $\hat x_{\rm s}$ and $\hat x_{\rm h}$ of the coexisting silicate-rich and helium-rich phases, at which the chemical potentials of both components are equal in the two phases, lie on the common tangent,
\begin{equation}
\left.\frac{\partial\Delta G_{\rm mix}}{\partial x}\right|_{\hat x_{\rm s}}=\left.\frac{\partial\Delta G_{\rm mix}}{\partial x}\right|_{\hat x_{\rm h}}=\frac{\Delta G_{\rm mix}(\hat x_{\rm h})-\Delta G_{\rm mix}(\hat x_{\rm s})}{\hat x_{\rm h}-\hat x_{\rm s}}.
\label{eq:tangent}
\end{equation}
The critical point at each temperature satisfies $\partial^2\Delta G_{\rm mix}/\partial x^2=\partial^3\Delta G_{\rm mix}/\partial x^3=0$, and we compute the critical pressure as the lowest pressure at which a gap opens,
\begin{equation}
P_{\rm crit}(T)=\min\left\{P:\ \min_x\frac{\partial^2\Delta G_{\rm mix}}{\partial x^2}\le0\right\}.
\label{eq:pcrit}
\end{equation}
An isopleth is the curve of the lowest temperatures at which $\hat x_{\rm s}$ reaches a given value.

We fit these eleven coefficients to 66 two-phase and 15 one-phase simulations, using the likelihood $-2\ln\mathcal{L}=\sum_{\rm two}(z_{\rm s}^2+z_{\rm h}^2)+\sum_{\rm one}(d/\bar\sigma)^2+\delta_{\rm c}^2$. For the two-phase simulations $z_{\rm s}=(\hat x_{\rm s}-x_{\rm s})/\sigma_{\rm s}$ and $z_{\rm h}=(\hat x_{\rm h}-x_{\rm h})/\sigma_{\rm h}$ measure the misfit to the simulated compositions in units of their $1\sigma$ thermal fluctuation across the 0.5 ns analysis window. In the 27 simulations whose helium-rich phase holds essentially no Mg, $z_{\rm h}$ is one-sided, $z_{\rm h}=\max(0,\,1-\Delta-\hat x_{\rm h})/\Delta$, with $\Delta=1/(N+1)$ and $N$ the number of helium atoms in that phase estimated by mass balance. For each one-phase simulation, $d=\min(x_{\rm He}^{\rm bulk}-\hat x_{\rm s},\,\hat x_{\rm h}-x_{\rm He}^{\rm bulk})$ is the depth of its bulk composition inside the model's two-phase region, and $d$ is 0 outside it. Its term in the likelihood is $(d/\bar\sigma)^2$, with $\bar\sigma$ the median fluctuation of the two-phase compositions on its isotherm. In the spirit of censored-data regression \citep[e.g.,][]{tobin1958a,kelly2007a}, the simulation is thus penalized only where the model separates it. A last term anchors the critical curve to the critical point of MgSiO$_3$ (Section \ref{sec:setup}), 6600 K and 0.14 GPa \citep{xiao2018a}, through its distance $\delta_{\rm c}$. Because the anchor leaves the critical helium mole fraction free, the low-pressure topology of the phase diagram remains unresolved. We take independent uniform priors on the eleven coefficients, centered on the best fit refined from the PySR expression and extending on either side ten standard deviations of a preliminary posterior. We also reject coefficients for which the two-phase region closes again as pressure rises, or for which the common-tangent calculation fails at one or more simulations. We sample the posterior with {Nautilus} \citep{lange2023a}, a Bayesian inference sampler. It combines importance nested sampling \citep{skilling2004a,skilling2006a} with exploration assisted by neural networks. 

The curves of Figures \ref{fig:coexistence} and \ref{fig:phase} are the medians over the posterior draws, and their bands the 2.5th-97.5th percentile range ($2\sigma$), conditional on this form and its anchor. Table \ref{tab:fitcoef} gives the posterior medians and $2\sigma$ ranges of the coefficients. The rise of the fitted critical curve to high pressure (Figure \ref{fig:phase}) resembles a type III critical line \citep{vankonynenburg1980a}. The fitted silicate-rich phase lies within 0.03 in mole fraction of the simulated $x_{\rm He}$ except near the critical curve. The simulations bracket where the surface closes at 7000, 8000 and 10,000 K, but its shape as it closes is uncertain. Fitted to the phase boundaries alone, the model should not be used for system properties beyond the coexistence surface.

Along an isobar, the Arrhenius law $\ln[x_{\rm He}/(1-x_{\rm He})]=a-\Delta H/RT$ \citep[e.g.,][]{paonita2005a}, fitted to the simulated solubilities at 2000-4000 K by least squares weighted by the standard errors of the mean, gives the apparent enthalpy of solution, $\Delta H=45\pm12$, $53.3\pm2.6$ and $60.4\pm4.4$ kJ\,mol$^{-1}$ ($2\sigma$) at 0.1, 1 and 10 GPa, and the states lie within 6\%, 3\% and 7\% of these straight lines (Figure \ref{fig:solfits}). Between 4000 and 6000 K the apparent enthalpy is instead 151 and 96 kJ\,mol$^{-1}$ at 1 and 10 GPa.

\section{Energetics of mixing}\label{app:mixing}

We compute the properties of mixing (Figure \ref{fig:mixing}, Table \ref{tab:mixing}) from one-phase, homogeneous simulations of the mixture and of both pure fluids at the same temperature and pressure. The simulations, of 6860-34,300 atoms, run for 50 ps at constant volume and temperature (NVT ensemble) with a time-step of 0.1 fs, at the mean volume of a preceding run at constant pressure. We average the last 40 ps and correct the volumes to the nominal pressure with the compressibility of each fluid from that run. With $x=x_{\rm He}$, the enthalpy, entropy or volume of mixing is $\Delta \Omega_{\rm mix}=\Omega-x\Omega_{\rm He}-(1-x)\Omega_{\rm MgSiO_3}$, where $\Omega$ is the property of the mixture and $\Omega_{\rm He}$ and $\Omega_{\rm MgSiO_3}$ those of the pure fluids, and $\Delta G_{\rm mix}=\Delta H_{\rm mix}-T\Delta S_{\rm mix}$. Because the potential returns the electronic free energy $E-TS_{\rm e}$, with $E$ the total energy and $S_{\rm e}$ the electronic entropy, we add $TS_{\rm e}$ to obtain the enthalpy $\Delta H_{\rm mix}$.

\label{app:entropy}We compute the ionic entropy from the velocity autocorrelation function with the two-phase thermodynamic method \citep{lin2003a} in its memory-function form \citep{desjarlais2013a}, following \citet{wilson2021a}, with a cutoff of 4 ps. It splits the vibrational spectrum of each species into solid-like and gas-like parts, weights the latter by the entropy of a hard-sphere fluid and adds the ideal mixing term of the species. The term $\ln z$ of the hard-sphere entropy, with $z$ the compressibility factor from the Carnahan-Starling equation of state \citep{carnahan1969a}, is included and changes the properties of mixing by less than their errors \citep[see][]{sun2017a,buarque2026a}. We add the electronic entropy $S_{\rm e}$ from a fit in pressure and composition, at each electron temperature, to the DFT values of the training set. For pure MgSiO$_3$ at 4000 K and 12.63 \AA$^3$ per atom (5 GPa), our entropy lies 1\% above that of \citet{gilmore2026a}, within their uncertainties.

Error bars are $2\sigma$ from block averages corrected for autocorrelation and include, for $\Delta H_{\rm mix}$ and $\Delta S_{\rm mix}$, the uncertainty of the fit to $S_{\rm e}$, which dominates the bars of $\Delta H_{\rm mix}$ and cancels in $\Delta G_{\rm mix}$. Those of $\Delta S_{\rm mix}$, $\Delta G_{\rm mix}$ and the excess entropy $S_{\rm ex}$ also include the spread over cutoffs of 0.5-4 ps.

\newpage
\section{Supplementary Information}\label{sec:supplementary}
\setcounter{figure}{0}
\renewcommand{\thefigure}{S\arabic{figure}}
\renewcommand{\theHfigure}{S\arabic{figure}}

\vspace{10mm}

\begin{figure*}[ht!]
\centering
\includegraphics[width=\textwidth,trim=0 5 0 0,clip]{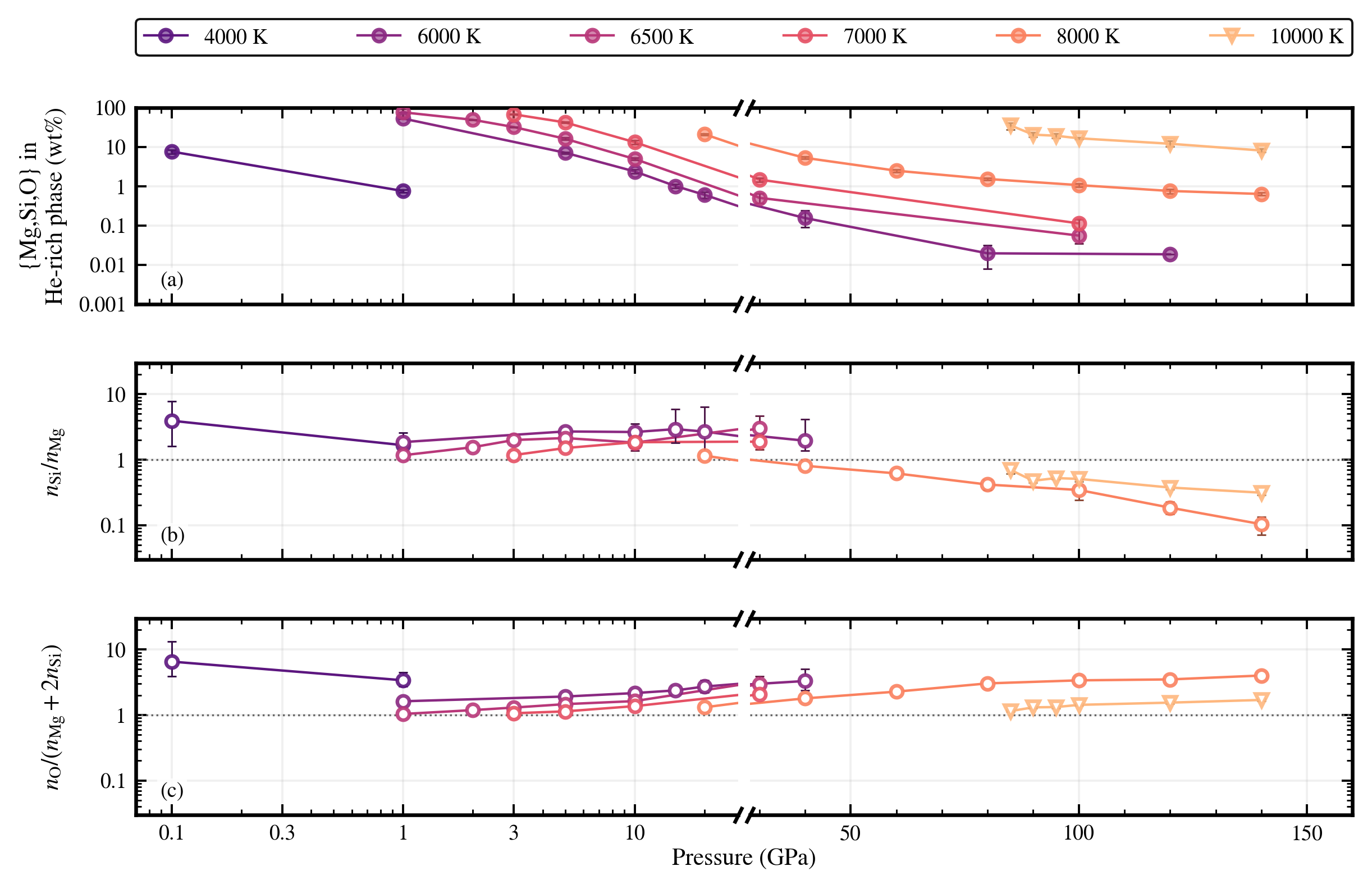}
\caption{Silicate content and composition of the helium-rich phase against pressure. Panel (a) gives the mass of magnesium (Mg), silicon (Si) and oxygen (O) as a percentage of the mass of the helium-rich phase. Panels (b) and (c) give the atom ratios $n_{\rm Si}/n_{\rm Mg}$ and $n_{\rm O}/(n_{\rm Mg}+2n_{\rm Si})$ of the phase, the second comparing oxygen with the amount that MgO and SiO$_2$ would need. Both are 1 for MgSiO$_3$ (dotted lines). While panel (a) is limited to systems with at least 0.01 Mg atoms per frame of the last 0.5 ns analysis window, the other two panels include systems where the denominator averages at least 0.1 atoms per frame. Colors give the temperature and lines join each temperature, and circles and down-triangles correspond to  $x_{\rm He}^{\rm bulk}$=0.83 and 0.91. Bars are $2\sigma$ standard errors of the mean. The pressure axis is logarithmic up to 28 GPa and linear above. Near the critical curve, silicate can make up more than half of the mass of the helium-rich phase, for instance 52 wt\% at 6000 K and 1 GPa, and differs from MgSiO$_3$ in composition. The helium mass fraction of Equation (\ref{eq:wHe}) is therefore only approximate for this phase there, whereas in the silicate-rich phase it agrees closely with the mass fraction counted element by element (Appendix \ref{app:analysis}).
}
\label{fig:elemental} 
\end{figure*}

\begin{figure*}
\centering
\includegraphics[width=\textwidth]{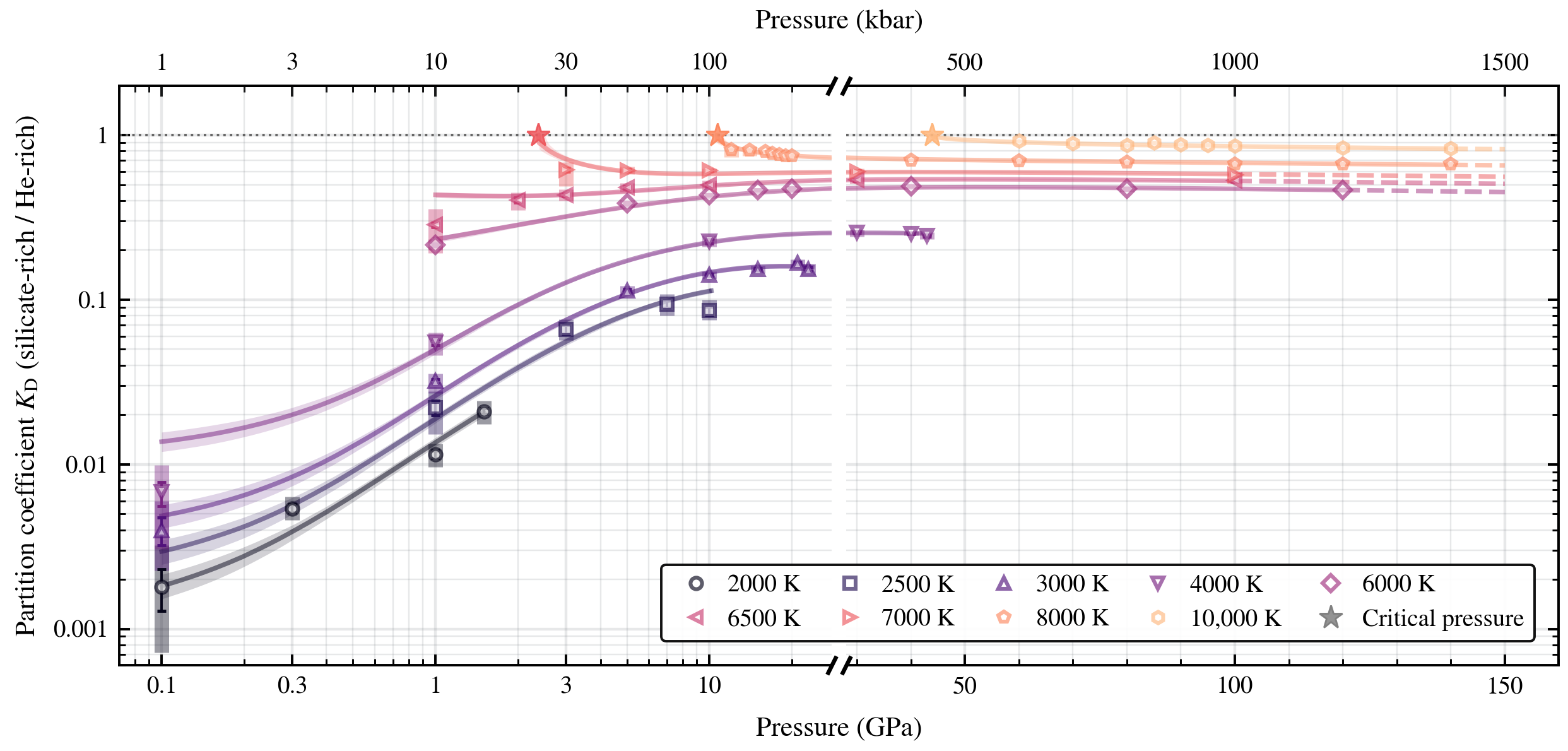}
\caption{Variation of the partition coefficient of helium between the coexisting phases against pressure from 2000 to 10,000 K. The partition coefficient $K_{\rm D}$ is defined as $x_{\rm He}^{\rm Sil-rich}/x_{\rm He}^{\rm He-rich}$ where $x_{\rm He}^{\rm Sil-rich}$ and $x_{\rm He}^{\rm He-rich}$ are the helium mole fractions in the silicate-rich and the helium-rich phase for the two-phase simulations of Figure \ref{fig:coexistence}. At 2000-4000 K the helium-rich phase is nearly pure helium, with $x_{\rm He}\ge0.9996$, so that there the partition coefficient equals the solubility. Thin bars are $2\sigma$ standard errors of the mean and translucent bars represent the $2\sigma$ thermal fluctuation. All curves for $K_{\rm D}$ are from the same asymmetric (subregular) solution model as shown in Figures \ref{fig:coexistence} and \ref{fig:phase} (Appendix \ref{app:model}), with bands representing their $2\sigma$ uncertainty. They end at the highest sampled pressure at 2000-4000 K and are dashed beyond it at 6000 K and above. At 7000 K and above they start from $K_{\rm D}=1$ at their critical pressure (stars; Section \ref{sec:miscibility}).  The pressure axis is logarithmic up to 28 GPa and linear above, and the top axis gives it in kbar. Helium favors the helium-rich phase at every state we simulated, strongly at low temperature and only weakly near the critical curve.}
\label{fig:partition}
\end{figure*}

\begin{figure*}
\centering
\includegraphics[width=\textwidth]{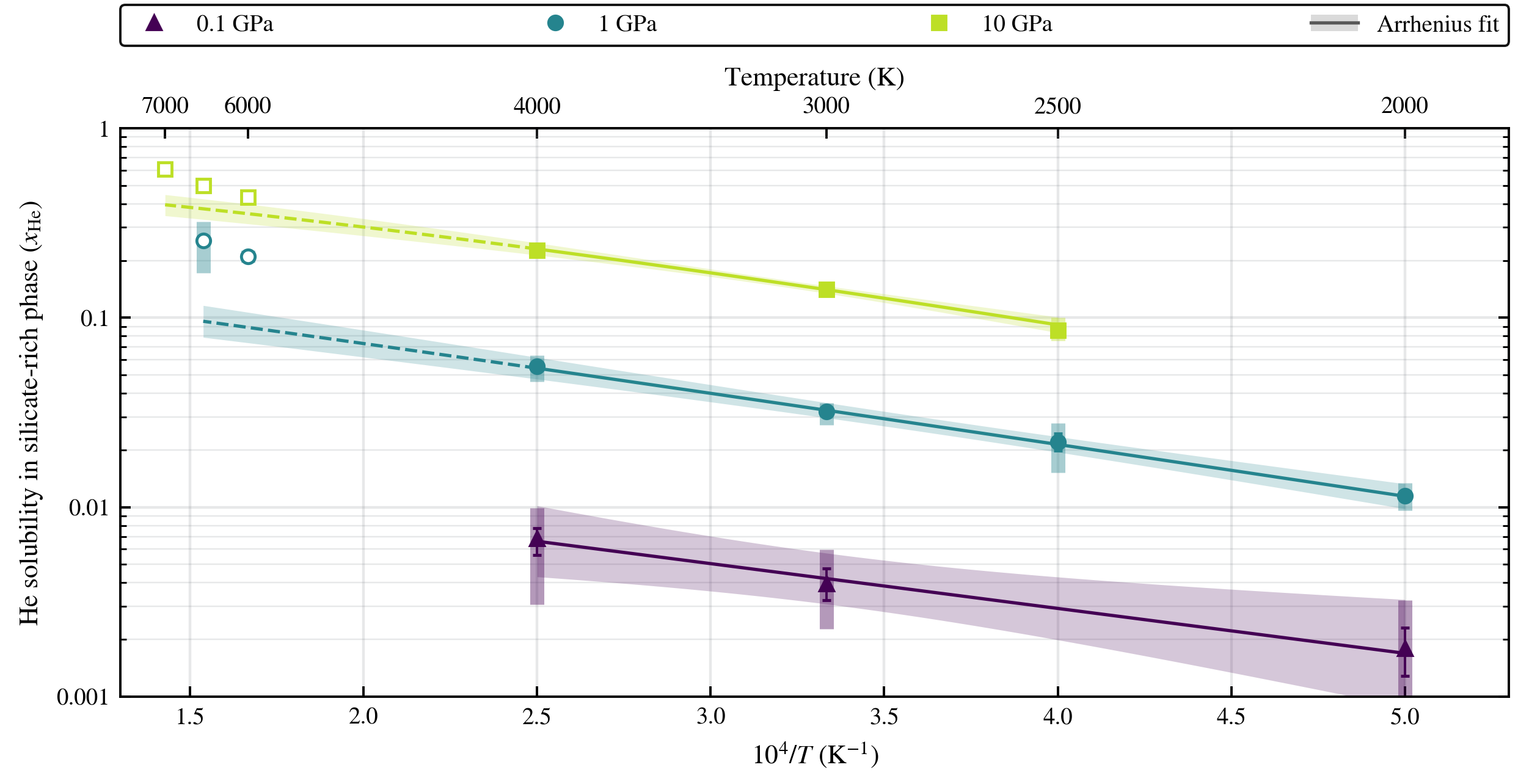}
\caption{Arrhenius fits to the solubility of helium at 0.1, 1 and 10 GPa. Shown is the helium mole fraction $x_{\rm He}$ of the silicate-rich phase against inverse temperature, with the temperature on the top axis. The lines are the Arrhenius fits of Appendix \ref{app:model} to the two-phase states at 2000-4000 K (filled symbols), solid over the fitted temperatures and dashed where extended to hotter states (open symbols). The slopes of these lines give the apparent enthalpies of solution, $\Delta H=45\pm12$, $53.3\pm2.6$ and $60.4\pm4.4$ kJ\,mol$^{-1}$ ($2\sigma$) at 0.1, 1 and 10 GPa, respectively. Thin bars are $2\sigma$ standard errors of the mean and translucent bars represent the $2\sigma$ thermal fluctuation. The bands are the $2\sigma$ range of each line when every fitted state carries its thermal fluctuation. The 0.1 GPa slope is the least certain because its silicate-rich phases hold only 5-18 helium atoms. Helium dissolves in the silicate at a cost in enthalpy that is nearly constant from 2000 to 4000 K, whereas above 4000 K its solubility rises faster than this Arrhenius law, and the open symbols lie above the dashed lines (see Sections \ref{sec:trend} and \ref{sec:mechanism}).}
\label{fig:solfits} 
\end{figure*}

\begin{figure*}[ht!]
\centering
\includegraphics[width=\textwidth]{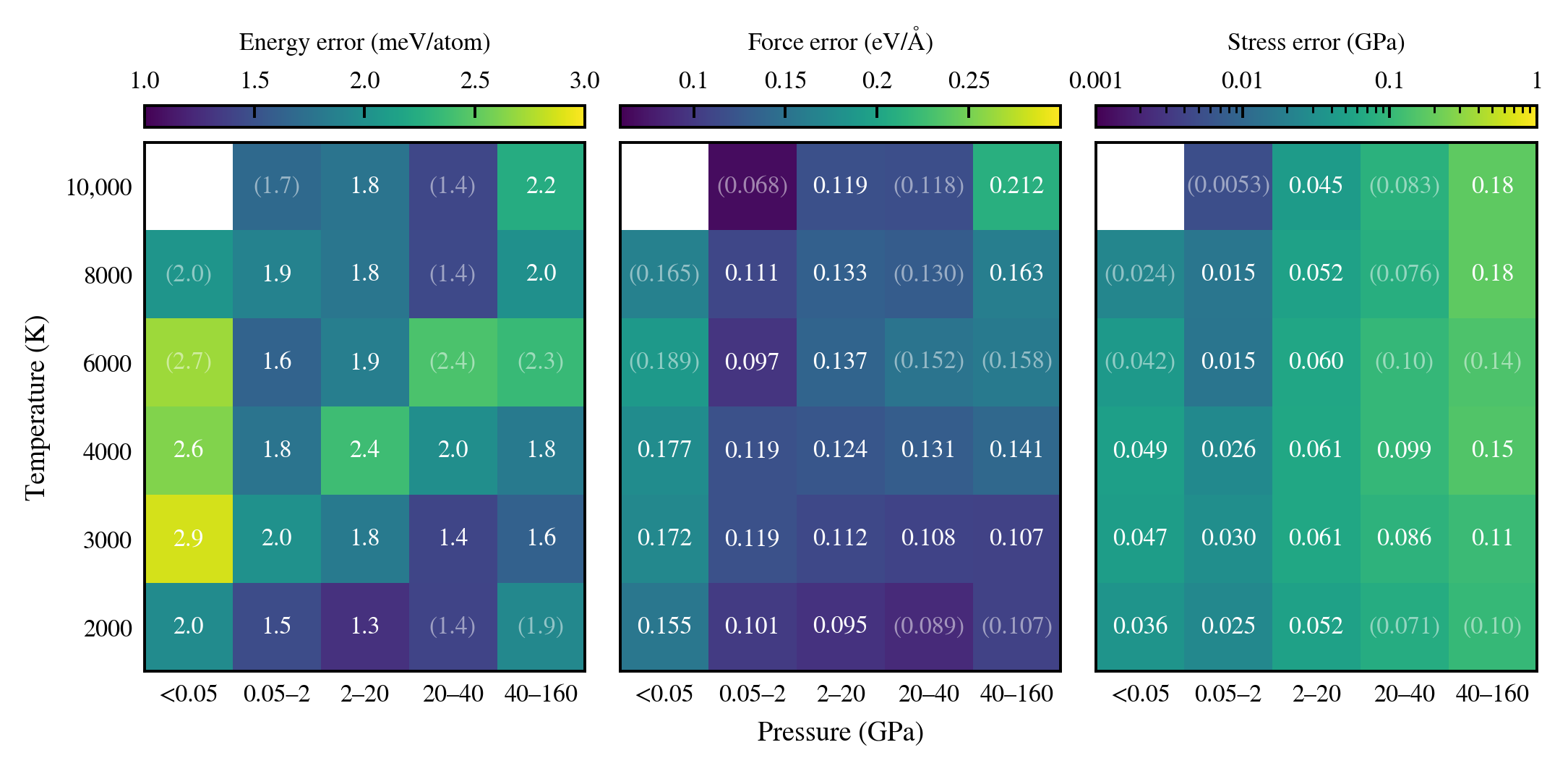}
\caption{Training set performance of the final machine-learning potential (MLP) across the sampled temperature-pressure-composition regimes of the reported simulations. The left panel gives the absolute error of the energy per atom, and the middle and right panels the root-mean-square errors of the force and stress components of a configuration, each cell the mean over its configurations. Colors represent the magnitudes. Numbers in parentheses mark cells with fewer than 100 configurations, and blank cells have none. Overall, the root-mean-square errors of the energy, force and stress are 2.78 meV\,atom$^{-1}$, 0.144 eV\,\AA$^{-1}$ and 0.09 GPa.
}
\label{fig:training} 
\end{figure*}

\begin{figure*}[ht!]
\centering
\includegraphics[width=\textwidth]{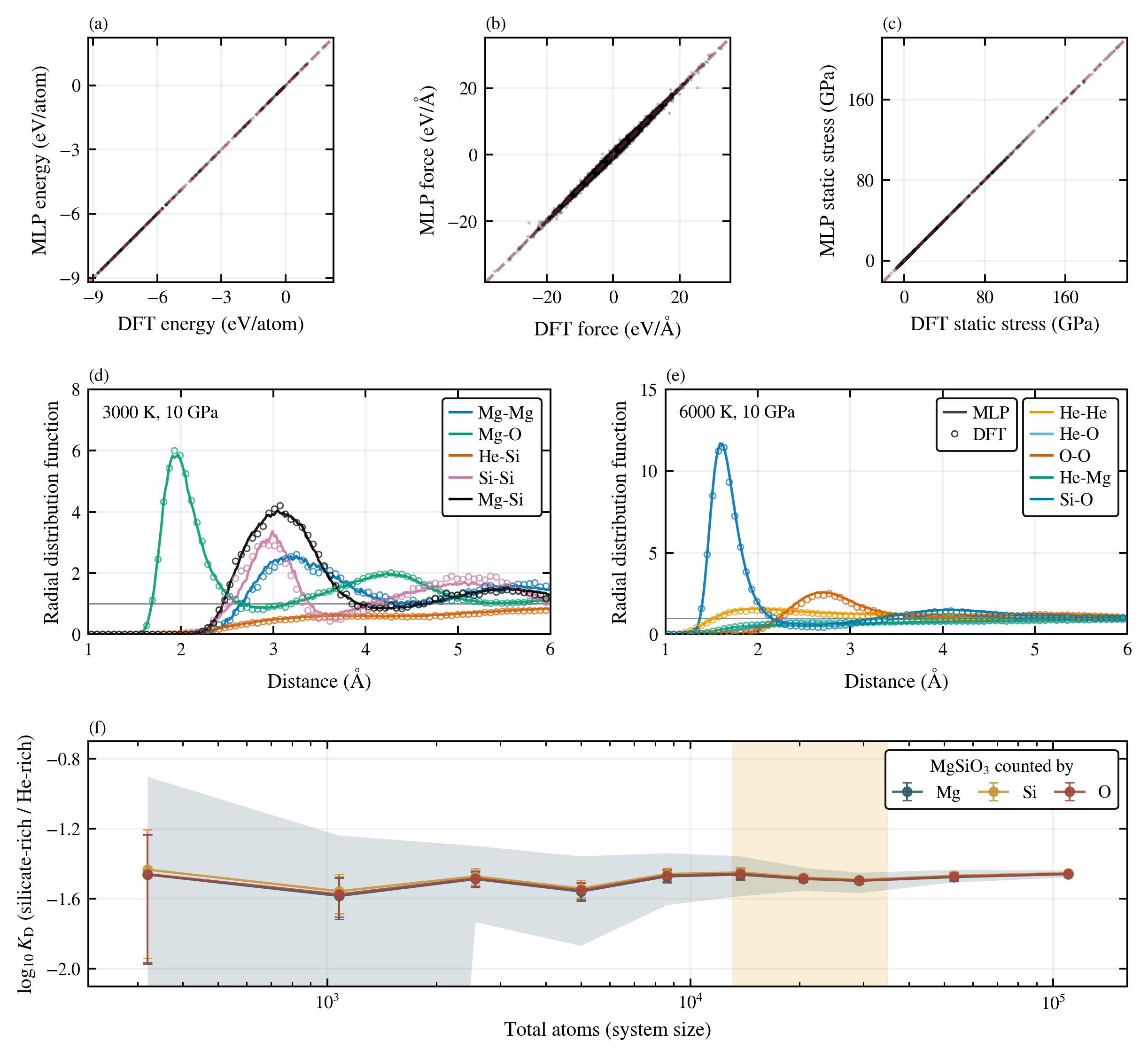}
\caption{Comparison of the machine-learning inter-atomic potential (MLP) predictions with density functional theory (DFT) calculations, and the dependence of the partition coefficient on system size. Panels (a-c) compare the energies, forces and static stresses predicted by the MLP with those from DFT for 168,840 atoms, corresponding to 469 energies, 506,520 force components and 2814 stress components at 1600-12,000 K, 0.05-180 GPa and ten compositions, and the dashed lines indicate perfect agreement. The root-mean-square errors are 2.75 meV\,atom$^{-1}$ in energy, 0.163 eV\,\AA$^{-1}$ in force and 0.145 GPa in stress. Panels (d) and (e) compare the radial distribution functions of five element pairs each (all unique) from the MLP (solid lines) and from DFT (open circles) for systems of 360 atoms with 36 MgSiO$_3$ formula units and 180 helium atoms. Panel (d) is at 3000 K and 10 GPa and panel (e) at 6000 K and 10 GPa. Panel (f) shows the logarithm of the partition coefficient, $\log_{10}K_{\rm D}$, at 3000 K, 1 GPa and $x_{\rm He}^{\rm bulk}=0.83$ as a function of the number of atoms in the simulation, with the MgSiO$_3$ formula units counted by magnesium, silicon or oxygen (colors). The bars are $2\sigma$ standard errors of the mean, the gray band shows the $2\sigma$ thermal fluctuation across time of the magnesium count, and the yellow vertical band marks our production cells of 13,720-34,300 atoms.}
\label{fig:parity} 
\end{figure*}

\begin{figure*}[ht!]
\centering
\includegraphics[width=\textwidth,trim=0 5 0 0,clip]{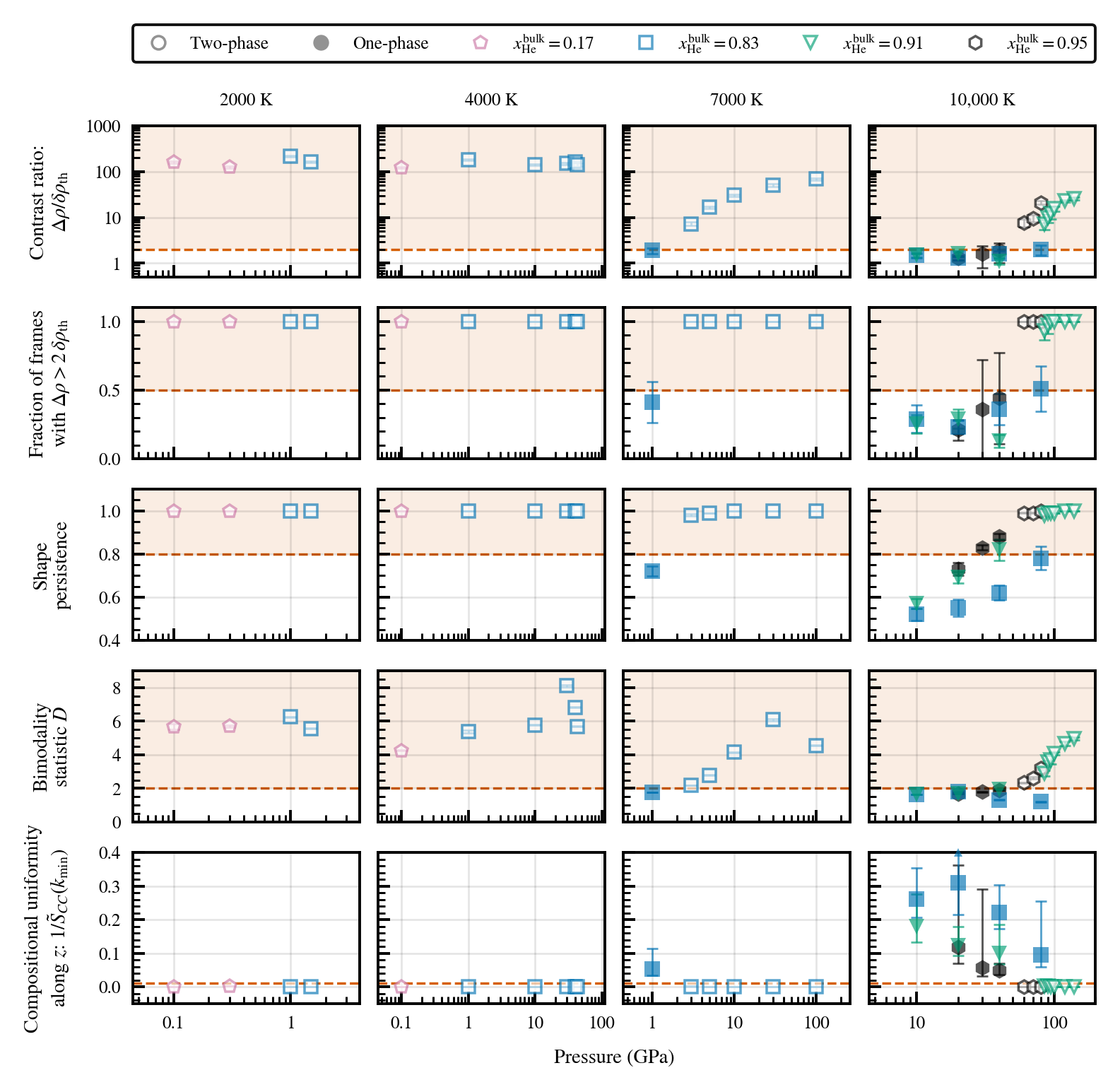}
\caption{Diagnostics that classify the simulations as one-phase or two-phase. The columns are the simulations at 2000, 4000, 7000 and 10,000 K. The rows correspond to the criteria defined in Appendix \ref{app:analysis}. Orange dashed lines mark the values across which we expect a system to transition between one-phase and two-phase, with the two-phase side shaded. Following Figure \ref{fig:coexistence}, open symbols are two-phase and filled symbols one-phase homogeneous simulations, and color and shape give $x_{\rm He}^{\rm bulk}$. Bars are $2\sigma$ standard errors, corrected for the correlation between frames. As evident from inter-comparison of these diagnostics, they are largely in agreement.
}
\label{fig:indicators} 
\end{figure*}

\begin{figure*}
\centering
\includegraphics[width=\textwidth,trim=0 5 0 0,clip]{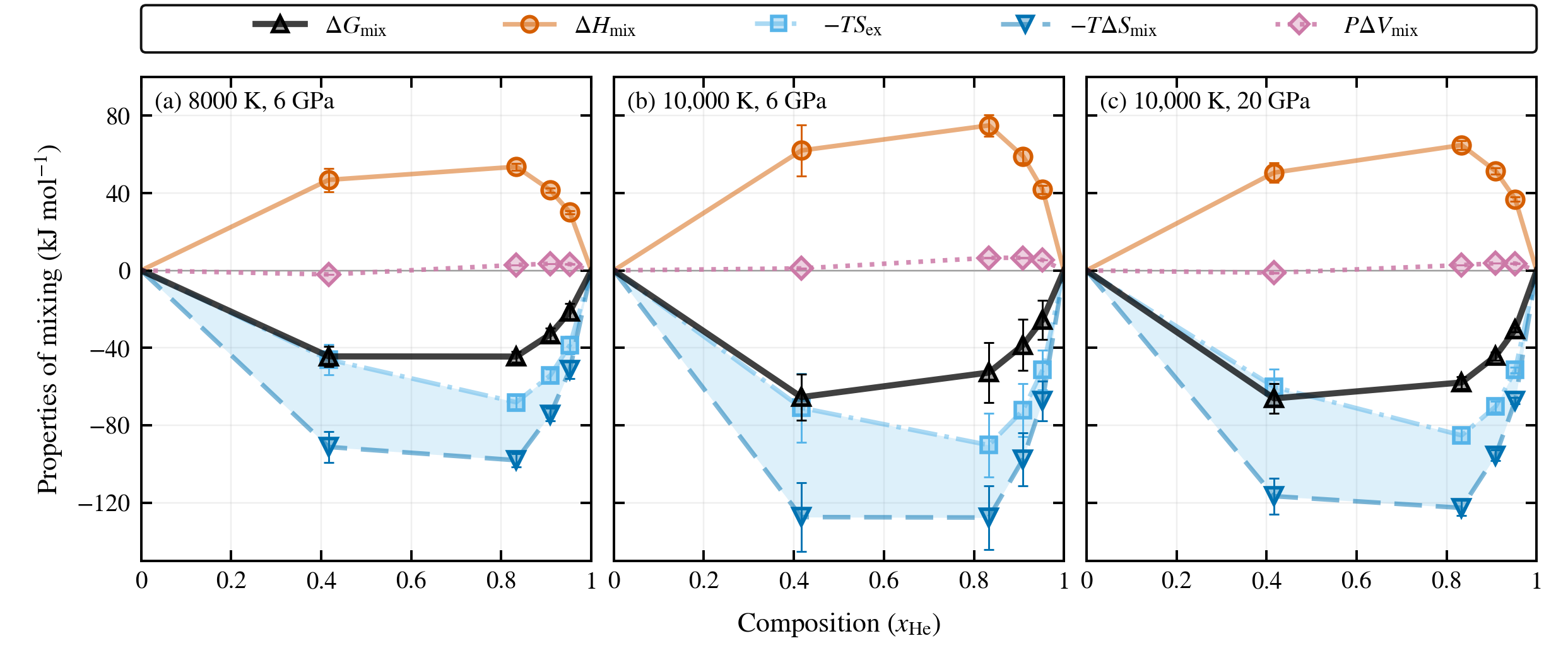}
\caption{Properties of mixing of homogeneous helium-silicate mixtures against composition, at (a) 8000 K and 6 GPa, (b) 10,000 K and 6 GPa and (c) 10,000 K and 20 GPa. The properties, as described in Appendix \ref{app:mixing}, are per mole of helium atoms plus MgSiO$_3$ formula units. Circles give the enthalpy of mixing ($\Delta H_{\rm mix}$), down-triangles the entropy of mixing contribution ($-T\Delta S_{\rm mix}$), and up-triangles the Gibbs energy of mixing ($\Delta G_{\rm mix}$). Squares correspond to the contribution of excess entropy ($-TS_{\rm ex}$), where the excess entropy $S_{\rm ex}$ is $\Delta S_{\rm mix}$ minus the ideal entropy of mixing ($S_{\rm ideal}$), so the shaded band between the two entropy curves is $TS_{\rm ideal}$ wide. Diamonds give $P\Delta V_{\rm mix}$, with $P$ the pressure of the panel and $\Delta V_{\rm mix}$ the volume of mixing. Error bars are $2\sigma$ (Appendix \ref{app:mixing}). In all twelve mixtures the enthalpy of mixing is positive. However, $T\Delta S_{\rm mix}$ is 1.6-2.3 times larger, so that the Gibbs energy of mixing is negative, and helium and MgSiO$_3$ mix because of the gain in entropy.}
\label{fig:mixing}
\end{figure*}

This section collects the supplementary Figures \ref{fig:elemental}-\ref{fig:mixing} and Tables \ref{tab:coexistence}-\ref{tab:fitcoef}, to which the main text and the other Appendix sections refer.

\vspace{10mm}

\clearpage

\clearpage

\clearpage

\clearpage

\clearpage

\clearpage

\clearpage

\setcounter{table}{0}
\renewcommand{\thetable}{S\arabic{table}}
\renewcommand{\theHtable}{S\arabic{table}}

\makeatletter
\def\LT@makecaption#1#2#3{\LT@mcol\LT@cols c{\hbox to\z@{\hss\LTcapwidth=\textwidth
\parbox[t]\LTcapwidth{\xdef\@currentlabel{\thetable}\sbox\@tempboxa{\small #2. #3}%
\ifdim\wd\@tempboxa>\hsize\small#2. #3\else\hbox to\hsize{\hfil\box\@tempboxa\hfil}\fi
\endgraf\vskip\baselineskip}\hss}}}
\makeatother
\begingroup
\setlength{\tabcolsep}{6.85pt}
\startlongtable
\begin{deluxetable*}{cccccccccccc}
\tabletypesize{\footnotesize}
\def\arraystretch{1.5}
\tablecaption{\hsize=\textwidth Compositions of the 81 simulations of Figure~\ref{fig:coexistence}. $N_{\rm atoms}$, $N_{\rm MgSiO_3}$ and $N_{\rm He}$ are the numbers of atoms, formula units and helium atoms in the cell, and $x_{\rm He}$ is that of Equation~(\ref{eq:xHe}). The helium-rich phase is given as its silicate content $1-x_{\rm He}$, which is 0, with no errors, where no magnesium atom was found in it. Uncertainties are $2\sigma$. $2\sigma_{\rm SEM}$ is the standard error of the mean and $2\sigma_{\rm th}$ the thermal fluctuation over the 0.5 ns analysis window. Values are rounded to three significant figures, and the data files give them in full.\label{tab:coexistence}}
\tablehead{\colhead{$T$ (K)} & \colhead{$P$ (GPa)} & \colhead{$x_{\rm He}^{\rm bulk}$} & \colhead{$N_{\rm atoms}$} & \colhead{$N_{\rm MgSiO_3}$} & \colhead{$N_{\rm He}$} & \multicolumn{3}{c}{Silicate-rich phase} & \multicolumn{3}{c}{Helium-rich phase} \\ \colhead{} & \colhead{} & \colhead{} & \colhead{} & \colhead{} & \colhead{} & \colhead{$x_{\rm He}$} & \colhead{$2\sigma_{\rm SEM}$} & \colhead{$2\sigma_{\rm th}$} & \colhead{$1-x_{\rm He}$} & \colhead{$2\sigma_{\rm SEM}$} & \colhead{$2\sigma_{\rm th}$} \\ \colhead{} & \colhead{} & \colhead{} & \colhead{} & \colhead{} & \colhead{} & \colhead{} & \colhead{($10^{-3}$)} & \colhead{($10^{-3}$)} & \colhead{} & \colhead{($10^{-4}$)} & \colhead{($10^{-4}$)}}
\startdata
2000 & 0.1 & 0.167 & 15,163 & 2916 & 583 & $1.80\times10^{-3}$ & $^{+0.51}_{-0.51}$ & $^{+1.4}_{-1.1}$ & 0 & \nodata & \nodata \\
2000 & 0.3 & 0.167 & 15,163 & 2916 & 583 & $5.39\times10^{-3}$ & $^{+0.31}_{-0.28}$ & $^{+0.99}_{-0.80}$ & 0 & \nodata & \nodata \\
2000 & 1 & 0.833 & 29,160 & 2916 & 14,580 & $0.0115$ & $^{+0.60}_{-0.59}$ & $^{+1.9}_{-1.9}$ & 0 & \nodata & \nodata \\
2000 & 1.5 & 0.833 & 13,720 & 1372 & 6860 & $0.0210$ & $^{+0.92}_{-0.82}$ & $^{+3.3}_{-3.5}$ & 0 & \nodata & \nodata \\
2500 & 1 & 0.833 & 13,720 & 1372 & 6860 & $0.0221$ & $^{+2.3}_{-2.2}$ & $^{+5.7}_{-6.9}$ & 0 & \nodata & \nodata \\
2500 & 3 & 0.833 & 13,720 & 1372 & 6860 & $0.0661$ & $^{+4.3}_{-4.4}$ & $^{+9.7}_{-9.3}$ & 0 & \nodata & \nodata \\
2500 & 7 & 0.833 & 13,720 & 1372 & 6860 & $0.0941$ & $^{+4.7}_{-4.7}$ & $^{+14}_{-14}$ & 0 & \nodata & \nodata \\
2500 & 10 & 0.833 & 13,720 & 1372 & 6860 & $0.0859$ & $^{+5.1}_{-4.9}$ & $^{+14}_{-11}$ & 0 & \nodata & \nodata \\
3000 & 0.1 & 0.167 & 15,163 & 2916 & 583 & $3.94\times10^{-3}$ & $^{+0.80}_{-0.71}$ & $^{+2.0}_{-1.7}$ & 0 & \nodata & \nodata \\
3000 & 1 & 0.833 & 29,160 & 2916 & 14,580 & $0.0321$ & $^{+0.9}_{-1.1}$ & $^{+3.5}_{-5.0}$ & 0 & \nodata & \nodata \\
3000 & 5 & 0.833 & 29,160 & 2916 & 14,580 & $0.113$ & $^{+2.3}_{-2.2}$ & $^{+7.4}_{-8.1}$ & 0 & \nodata & \nodata \\
3000 & 10 & 0.833 & 29,160 & 2916 & 14,580 & $0.142$ & $^{+2.1}_{-2.0}$ & $^{+6.8}_{-7.3}$ & 0 & \nodata & \nodata \\
3000 & 15 & 0.833 & 29,160 & 2916 & 14,580 & $0.153$ & $^{+3.1}_{-3.0}$ & $^{+8.6}_{-7.6}$ & 0 & \nodata & \nodata \\
3000 & 21 & 0.833 & 13,720 & 1372 & 6860 & $0.167$ & $^{+2.2}_{-2.5}$ & $^{+9}_{-10}$ & 0 & \nodata & \nodata \\
3000 & 23 & 0.833 & 13,720 & 1372 & 6860 & $0.153$ & $^{+4.9}_{-4.6}$ & $^{+12}_{-13}$ & 0 & \nodata & \nodata \\
4000 & 0.1 & 0.167 & 15,163 & 2916 & 583 & $6.82\times10^{-3}$ & $^{+0.9}_{-1.3}$ & $^{+3.1}_{-3.8}$ & $3.09\times10^{-4}$ & $^{+1.6}_{-1.6}$ & $^{+16}_{-3}$ \\
4000 & 1 & 0.833 & 29,160 & 2916 & 14,580 & $0.0554$ & $^{+2.4}_{-2.4}$ & $^{+7.9}_{-9.4}$ & $9.9\times10^{-5}$ & $^{+0.24}_{-0.24}$ & $^{+0.44}_{-0.28}$ \\
4000 & 10 & 0.833 & 29,160 & 2916 & 14,580 & $0.227$ & $^{+7.3}_{-7.4}$ & $^{+19}_{-18}$ & 0 & \nodata & \nodata \\
4000 & 30 & 0.833 & 29,160 & 2916 & 14,580 & $0.258$ & $^{+3.0}_{-4.3}$ & $^{+8}_{-17}$ & 0 & \nodata & \nodata \\
4000 & 40 & 0.833 & 29,160 & 2916 & 14,580 & $0.252$ & $^{+2.3}_{-2.0}$ & $^{+8.4}_{-7.2}$ & 0 & \nodata & \nodata \\
4000 & 43 & 0.833 & 13,720 & 1372 & 6860 & $0.245$ & $^{+3.7}_{-3.3}$ & $^{+12}_{-12}$ & 0 & \nodata & \nodata \\
6000 & 1 & 0.417 & 16,663 & 2916 & 2083 & $0.211$ & $^{+3.7}_{-4.2}$ & $^{+15}_{-15}$ & $0.0218$ & $^{+24}_{-17}$ & $^{+167}_{-116}$ \\
6000 & 5 & 0.833 & 29,160 & 2916 & 14,580 & $0.384$ & $^{+6.5}_{-6.2}$ & $^{+20}_{-18}$ & $1.03\times10^{-3}$ & $^{+1.4}_{-1.2}$ & $^{+6.5}_{-5.9}$ \\
6000 & 10 & 0.833 & 29,160 & 2916 & 14,580 & $0.433$ & $^{+3.3}_{-2.8}$ & $^{+14}_{-13}$ & $3.06\times10^{-4}$ & $^{+0.84}_{-0.77}$ & $^{+2.9}_{-3.1}$ \\
6000 & 15 & 0.833 & 29,160 & 2916 & 14,580 & $0.464$ & $^{+3.7}_{-4.3}$ & $^{+13}_{-14}$ & $1.11\times10^{-4}$ & $^{+0.59}_{-0.53}$ & $^{+3.1}_{-1.1}$ \\
6000 & 20 & 0.833 & 29,160 & 2916 & 14,580 & $0.473$ & $^{+10}_{-11}$ & $^{+19}_{-25}$ & $6.4\times10^{-5}$ & $^{+0.36}_{-0.30}$ & $^{+2.6}_{-0.6}$ \\
6000 & 40 & 0.833 & 29,160 & 2916 & 14,580 & $0.489$ & $^{+5.2}_{-4.5}$ & $^{+16}_{-10}$ & $1.8\times10^{-5}$ & $^{+0.18}_{-0.12}$ & $^{+1.1}_{-0.2}$ \\
6000 & 80 & 0.833 & 29,160 & 2916 & 14,580 & $0.472$ & $^{+5.8}_{-6.0}$ & $^{+16}_{-19}$ & $2\times10^{-6}$ & $^{+0.0077}_{-0.0077}$ & $^{+0}_{-0.020}$ \\
6000 & 120 & 0.833 & 29,160 & 2916 & 14,580 & $0.464$ & $^{+2.7}_{-3.2}$ & $^{+8}_{-13}$ & $1\times10^{-6}$ & $^{+0.011}_{-0.011}$ & $^{+0}_{-0.010}$ \\
6500 & 1 & 0.833 & 13,720 & 1372 & 6860 & $0.257$ & $^{+7.5}_{-8.8}$ & $^{+66}_{-84}$ & $0.0995$ & $^{+37}_{-37}$ & $^{+394}_{-185}$ \\
6500 & 2 & 0.833 & 13,720 & 1372 & 6860 & $0.392$ & $^{+14}_{-14}$ & $^{+43}_{-49}$ & $0.0255$ & $^{+7.4}_{-9.0}$ & $^{+33}_{-37}$ \\
6500 & 3 & 0.833 & 13,720 & 1372 & 6860 & $0.430$ & $^{+6.6}_{-8.0}$ & $^{+33}_{-34}$ & $0.0101$ & $^{+6.7}_{-6.6}$ & $^{+34}_{-25}$ \\
6500 & 5 & 0.833 & 13,720 & 1372 & 6860 & $0.479$ & $^{+7.3}_{-7.8}$ & $^{+32}_{-31}$ & $3.68\times10^{-3}$ & $^{+4.9}_{-3.9}$ & $^{+28}_{-19}$ \\
6500 & 10 & 0.833 & 13,720 & 1372 & 6860 & $0.498$ & $^{+9}_{-11}$ & $^{+30}_{-35}$ & $1.05\times10^{-3}$ & $^{+2.9}_{-3.4}$ & $^{+16}_{-10}$ \\
6500 & 30 & 0.833 & 13,720 & 1372 & 6860 & $0.534$ & $^{+6.9}_{-7.6}$ & $^{+20}_{-27}$ & $4.6\times10^{-5}$ & $^{+0.12}_{-0.14}$ & $^{+2.8}_{-0.5}$ \\
6500 & 100 & 0.833 & 13,720 & 1372 & 6860 & $0.528$ & $^{+5.7}_{-6.5}$ & $^{+14}_{-21}$ & $8\times10^{-6}$ & $^{+0.085}_{-0.054}$ & $^{+0}_{-0.080}$ \\
7000 & 1 & 0.833 & 13,720 & 1372 & 6860 & \multicolumn{6}{c}{one phase} \\
7000 & 3 & 0.833 & 13,720 & 1372 & 6860 & $0.574$ & $^{+16}_{-18}$ & $^{+69}_{-121}$ & $0.0670$ & $^{+33}_{-39}$ & $^{+167}_{-299}$ \\
7000 & 5 & 0.833 & 13,720 & 1372 & 6860 & $0.600$ & $^{+6.4}_{-6.5}$ & $^{+27}_{-32}$ & $0.0203$ & $^{+15}_{-14}$ & $^{+75}_{-75}$ \\
7000 & 10 & 0.833 & 13,720 & 1372 & 6860 & $0.608$ & $^{+4.0}_{-3.7}$ & $^{+16}_{-20}$ & $3.37\times10^{-3}$ & $^{+7.0}_{-6.0}$ & $^{+32}_{-23}$ \\
7000 & 30 & 0.833 & 13,720 & 1372 & 6860 & $0.601$ & $^{+8.9}_{-8.3}$ & $^{+27}_{-22}$ & $2.53\times10^{-4}$ & $^{+0.63}_{-0.59}$ & $^{+9.2}_{-2.5}$ \\
7000 & 100 & 0.833 & 13,720 & 1372 & 6860 & $0.576$ & $^{+4.8}_{-6.4}$ & $^{+13}_{-22}$ & $1.9\times10^{-5}$ & $^{+0.18}_{-0.16}$ & $^{+4.2}_{-0.2}$ \\
8000 & 1 & 0.417 & 16,663 & 2916 & 2083 & \multicolumn{6}{c}{one phase} \\
8000 & 1 & 0.833 & 29,160 & 2916 & 14,580 & \multicolumn{6}{c}{one phase} \\
8000 & 6 & 0.909 & 20,580 & 1372 & 13,720 & \multicolumn{6}{c}{one phase} \\
8000 & 8 & 0.909 & 20,580 & 1372 & 13,720 & \multicolumn{6}{c}{one phase} \\
8000 & 10 & 0.417 & 16,663 & 2916 & 2083 & \multicolumn{6}{c}{one phase} \\
8000 & 10 & 0.833 & 29,160 & 2916 & 14,580 & \multicolumn{6}{c}{one phase} \\
8000 & 10 & 0.909 & 20,580 & 1372 & 13,720 & \multicolumn{6}{c}{one phase} \\
8000 & 12 & 0.909 & 20,580 & 1372 & 13,720 & $0.780$ & $^{+6.1}_{-5.9}$ & $^{+38}_{-76}$ & $0.0408$ & $^{+12}_{-13}$ & $^{+91}_{-224}$ \\
8000 & 14 & 0.909 & 20,580 & 1372 & 13,720 & $0.780$ & $^{+11}_{-11}$ & $^{+47}_{-56}$ & $0.0334$ & $^{+36}_{-38}$ & $^{+129}_{-161}$ \\
8000 & 16 & 0.909 & 20,580 & 1372 & 13,720 & $0.782$ & $^{+2.7}_{-2.5}$ & $^{+13}_{-28}$ & $0.0180$ & $^{+29}_{-26}$ & $^{+84}_{-52}$ \\
8000 & 17 & 0.909 & 20,580 & 1372 & 13,720 & $0.767$ & $^{+7.9}_{-8.8}$ & $^{+26}_{-30}$ & $0.0100$ & $^{+8.1}_{-9.6}$ & $^{+49}_{-29}$ \\
8000 & 18 & 0.909 & 20,580 & 1372 & 13,720 & $0.752$ & $^{+5.2}_{-6.2}$ & $^{+30}_{-22}$ & $9.62\times10^{-3}$ & $^{+13}_{-13}$ & $^{+39}_{-39}$ \\
8000 & 19 & 0.909 & 20,580 & 1372 & 13,720 & $0.743$ & $^{+7.0}_{-7.8}$ & $^{+24}_{-20}$ & $8.35\times10^{-3}$ & $^{+2.8}_{-3.2}$ & $^{+27}_{-24}$ \\
8000 & 20 & 0.833 & 29,160 & 2916 & 14,580 & $0.745$ & $^{+2.6}_{-2.5}$ & $^{+11}_{-9}$ & $8.37\times10^{-3}$ & $^{+6.6}_{-6.6}$ & $^{+67}_{-46}$ \\
8000 & 40 & 0.833 & 29,160 & 2916 & 14,580 & $0.703$ & $^{+1.4}_{-1.5}$ & $^{+7.1}_{-7.5}$ & $1.82\times10^{-3}$ & $^{+1.9}_{-1.7}$ & $^{+22}_{-15}$ \\
8000 & 60 & 0.833 & 29,160 & 2916 & 14,580 & $0.699$ & $^{+3.1}_{-2.6}$ & $^{+10}_{-7}$ & $8.24\times10^{-4}$ & $^{+1.0}_{-1.2}$ & $^{+13}_{-8}$ \\
8000 & 80 & 0.833 & 29,160 & 2916 & 14,580 & $0.683$ & $^{+2.5}_{-3.3}$ & $^{+9}_{-11}$ & $4.94\times10^{-4}$ & $^{+0.43}_{-0.39}$ & $^{+11}_{-5}$ \\
8000 & 100 & 0.833 & 29,160 & 2916 & 14,580 & $0.669$ & $^{+4.8}_{-5.0}$ & $^{+12}_{-12}$ & $3.42\times10^{-4}$ & $^{+0.56}_{-0.51}$ & $^{+7.5}_{-3.4}$ \\
8000 & 120 & 0.833 & 29,160 & 2916 & 14,580 & $0.669$ & $^{+1.7}_{-2.0}$ & $^{+7.0}_{-7.8}$ & $2.86\times10^{-4}$ & $^{+0.50}_{-0.49}$ & $^{+8.4}_{-2.9}$ \\
8000 & 140 & 0.833 & 29,160 & 2916 & 14,580 & $0.669$ & $^{+2.9}_{-2.4}$ & $^{+10}_{-8}$ & $2.43\times10^{-4}$ & $^{+0.27}_{-0.27}$ & $^{+7.0}_{-2.4}$ \\
10,000 & 10 & 0.833 & 13,720 & 1372 & 6860 & \multicolumn{6}{c}{one phase} \\
10,000 & 10 & 0.909 & 20,580 & 1372 & 13,720 & \multicolumn{6}{c}{one phase} \\
10,000 & 20 & 0.833 & 13,720 & 1372 & 6860 & \multicolumn{6}{c}{one phase} \\
10,000 & 20 & 0.909 & 20,580 & 1372 & 13,720 & \multicolumn{6}{c}{one phase} \\
10,000 & 20 & 0.952 & 34,300 & 1372 & 27,440 & \multicolumn{6}{c}{one phase} \\
10,000 & 30 & 0.952 & 34,300 & 1372 & 27,440 & \multicolumn{6}{c}{one phase} \\
10,000 & 40 & 0.833 & 13,720 & 1372 & 6860 & \multicolumn{6}{c}{one phase} \\
10,000 & 40 & 0.909 & 20,580 & 1372 & 13,720 & \multicolumn{6}{c}{one phase} \\
10,000 & 40 & 0.952 & 34,300 & 1372 & 27,440 & \multicolumn{6}{c}{one phase} \\
10,000 & 60 & 0.952 & 34,300 & 1372 & 27,440 & $0.908$ & $^{+2.5}_{-3.8}$ & $^{+8}_{-26}$ & $0.0187$ & $^{+5.7}_{-6.4}$ & $^{+27}_{-30}$ \\
10,000 & 70 & 0.952 & 34,300 & 1372 & 27,440 & $0.879$ & $^{+4.0}_{-6.0}$ & $^{+17}_{-22}$ & $0.0137$ & $^{+16}_{-17}$ & $^{+39}_{-37}$ \\
10,000 & 80 & 0.833 & 13,720 & 1372 & 6860 & \multicolumn{6}{c}{one phase} \\
10,000 & 80 & 0.952 & 34,300 & 1372 & 27,440 & $0.863$ & $^{+3.1}_{-3.1}$ & $^{+9}_{-11}$ & $5.73\times10^{-3}$ & $^{+3.0}_{-3.1}$ & $^{+14}_{-14}$ \\
10,000 & 85 & 0.909 & 20,580 & 1372 & 13,720 & $0.878$ & $^{+2.2}_{-2.0}$ & $^{+10}_{-13}$ & $0.0243$ & $^{+54}_{-68}$ & $^{+166}_{-243}$ \\
10,000 & 90 & 0.909 & 20,580 & 1372 & 13,720 & $0.867$ & $^{+1.9}_{-1.9}$ & $^{+10}_{-18}$ & $0.0129$ & $^{+23}_{-22}$ & $^{+125}_{-101}$ \\
10,000 & 95 & 0.909 & 20,580 & 1372 & 13,720 & $0.862$ & $^{+5.2}_{-4.6}$ & $^{+16}_{-11}$ & $0.0114$ & $^{+23}_{-20}$ & $^{+113}_{-85}$ \\
10,000 & 100 & 0.909 & 20,580 & 1372 & 13,720 & $0.856$ & $^{+2.2}_{-2.9}$ & $^{+8}_{-11}$ & $9.25\times10^{-3}$ & $^{+5.5}_{-6.3}$ & $^{+74}_{-54}$ \\
10,000 & 120 & 0.909 & 20,580 & 1372 & 13,720 & $0.833$ & $^{+3.0}_{-3.3}$ & $^{+10}_{-13}$ & $6.93\times10^{-3}$ & $^{+18}_{-13}$ & $^{+92}_{-45}$ \\
10,000 & 140 & 0.909 & 20,580 & 1372 & 13,720 & $0.831$ & $^{+4.4}_{-4.5}$ & $^{+11}_{-12}$ & $4.53\times10^{-3}$ & $^{+5.9}_{-5.2}$ & $^{+41}_{-31}$
\enddata
\end{deluxetable*}
\endgroup

\par\ifdim\pagetotal>\pagegoal\else\clearpage\fi
\begingroup
\setlength{\tabcolsep}{10.17pt}
\startlongtable
\begin{deluxetable*}{cccccccc}
\tabletypesize{\footnotesize}
\def\arraystretch{1.5}
\tablecaption{\hsize=\textwidth Properties of mixing of the twelve one-phase mixtures of Figure~\ref{fig:mixing}, per mole of helium atoms plus MgSiO$_3$ formula units, from the simulations of Table~\ref{tab:mixingcells} (Appendix~\ref{app:mixing}). $\Delta S_{\rm mix}$ is the total entropy of mixing and $S_{\rm ex}$ the excess entropy. $\Delta H_{\rm mix}$ is the enthalpy of mixing, $\Delta V_{\rm mix}$ the volume of mixing, and $\Delta G_{\rm mix}$ the Gibbs energy of mixing. Uncertainties are $2\sigma$.\label{tab:mixing}}
\tablehead{\colhead{Temperature} & \colhead{Pressure} & \colhead{$x_{\rm He}$} & \colhead{$\Delta H_{\rm mix}$} & \colhead{$\Delta S_{\rm mix}$} & \colhead{$S_{\rm ex}$} & \colhead{$\Delta V_{\rm mix}$} & \colhead{$\Delta G_{\rm mix}$} \\ \colhead{(K)} & \colhead{(GPa)} & \colhead{} & \colhead{(kJ\,mol$^{-1}$)} & \colhead{(J\,mol$^{-1}$\,K$^{-1}$)} & \colhead{(J\,mol$^{-1}$\,K$^{-1}$)} & \colhead{(cm$^3$\,mol$^{-1}$)} & \colhead{(kJ\,mol$^{-1}$)}}
\startdata
8000 & 6 & 0.417 & $46.8\pm6.0$ & $11.4\pm1.0$ & $5.8\pm1.0$ & $-0.343\pm0.021$ & $-44.4\pm5.1$ \\
8000 & 6 & 0.833 & $53.6\pm1.8$ & $12.3\pm0.4$ & $8.5\pm0.4$ & $0.473\pm0.009$ & $-44.5\pm2.8$ \\
8000 & 6 & 0.909 & $41.5\pm1.1$ & $9.3\pm0.4$ & $6.8\pm0.4$ & $0.580\pm0.008$ & $-33.0\pm3.2$ \\
8000 & 6 & 0.952 & $30.0\pm0.8$ & $6.4\pm0.6$ & $4.8\pm0.6$ & $0.546\pm0.005$ & $-21.3\pm4.4$ \\
10,000 & 6 & 0.417 & $62.0\pm13.1$ & $12.7\pm1.8$ & $7.1\pm1.8$ & $0.178\pm0.037$ & $-65.5\pm11.9$ \\
10,000 & 6 & 0.833 & $75.0\pm5.5$ & $12.8\pm1.6$ & $9.0\pm1.6$ & $1.084\pm0.012$ & $-52.8\pm15.5$ \\
10,000 & 6 & 0.909 & $59.0\pm3.4$ & $9.8\pm1.4$ & $7.2\pm1.4$ & $1.092\pm0.007$ & $-38.5\pm13.2$ \\
10,000 & 6 & 0.952 & $41.9\pm2.1$ & $6.7\pm1.0$ & $5.1\pm1.0$ & $0.899\pm0.005$ & $-25.5\pm10.0$ \\
10,000 & 20 & 0.417 & $50.5\pm5.2$ & $11.7\pm0.9$ & $6.0\pm0.9$ & $-0.060\pm0.007$ & $-66.1\pm7.7$ \\
10,000 & 20 & 0.833 & $64.8\pm2.3$ & $12.3\pm0.4$ & $8.5\pm0.4$ & $0.138\pm0.003$ & $-57.9\pm3.1$ \\
10,000 & 20 & 0.909 & $51.4\pm1.7$ & $9.6\pm0.3$ & $7.0\pm0.3$ & $0.185\pm0.002$ & $-44.3\pm2.2$ \\
10,000 & 20 & 0.952 & $36.9\pm1.1$ & $6.7\pm0.2$ & $5.1\pm0.2$ & $0.181\pm0.002$ & $-30.5\pm1.2$
\enddata
\end{deluxetable*}
\endgroup

\par\ifdim\pagetotal>\pagegoal\else\clearpage\fi
\begingroup
\setlength{\tabcolsep}{10.97pt}
\startlongtable
\begin{deluxetable*}{cccccccc}
\tabletypesize{\footnotesize}
\def\arraystretch{1.5}
\tablecaption{\hsize=\textwidth Enthalpy $H$, entropy $S$ and volume $V$ per atom, counting atoms of every element, of the one-phase simulations behind Table~\ref{tab:mixing}, including the pure fluids ($x_{\rm He}=0$ and 1). $H$ includes $TS_{\rm e}$, with $S_{\rm e}$ the electronic entropy, and uses the nominal pressure and the volume of the simulated cell. $S$ is the ionic entropy plus $S_{\rm e}$ (Appendix~\ref{app:entropy}). The entropy method overestimates $S$ by 0.2-0.5\,$k_{\rm B}$ per atom for pure helium. $V$ is corrected to the nominal pressure. Uncertainties are $2\sigma$. \label{tab:mixingcells}}
\tablehead{\colhead{Temperature} & \colhead{Pressure} & \colhead{$x_{\rm He}$} & \colhead{$N_{\rm MgSiO_3}$} & \colhead{$N_{\rm He}$} & \colhead{$H$} & \colhead{$S$} & \colhead{$V$} \\ \colhead{(K)} & \colhead{(GPa)} & \colhead{} & \colhead{} & \colhead{} & \colhead{(eV\,atom$^{-1}$)} & \colhead{($k_{\rm B}$\,atom$^{-1}$)} & \colhead{(\AA$^3$\,atom$^{-1}$)}}
\startdata
8000 & 6 & 0 & 1372 & 0 & $-5.2710\pm0.0181$ & $15.125\pm0.026$ & $16.4088\pm0.0086$ \\
8000 & 6 & 0.417 & 2916 & 2083 & $-4.2411\pm0.0100$ & $15.268\pm0.016$ & $17.4106\pm0.0071$ \\
8000 & 6 & 0.833 & 2916 & 14,580 & $-1.4005\pm0.0068$ & $14.937\pm0.012$ & $21.5711\pm0.0070$ \\
8000 & 6 & 0.909 & 1372 & 13,720 & $-0.2395\pm0.0053$ & $14.515\pm0.009$ & $23.3702\pm0.0089$ \\
8000 & 6 & 0.952 & 1372 & 27,440 & $0.6500\pm0.0054$ & $14.056\pm0.009$ & $24.6768\pm0.0047$ \\
8000 & 6 & 1 & 0 & 13,720 & $1.8032\pm0.0003$ & $12.979\pm0.012$ & $25.7910\pm0.0053$ \\
10,000 & 6 & 0 & 1372 & 0 & $-4.2147\pm0.0329$ & $16.454\pm0.040$ & $19.5879\pm0.0110$ \\
10,000 & 6 & 0.417 & 1372 & 980 & $-3.2180\pm0.0288$ & $16.544\pm0.039$ & $20.9804\pm0.0158$ \\
10,000 & 6 & 0.833 & 1372 & 6860 & $-0.5331\pm0.0301$ & $15.896\pm0.036$ & $25.8842\pm0.0103$ \\
10,000 & 6 & 0.909 & 1372 & 13,720 & $0.5213\pm0.0234$ & $15.342\pm0.028$ & $27.8717\pm0.0063$ \\
10,000 & 6 & 0.952 & 1372 & 27,440 & $1.2948\pm0.0175$ & $14.767\pm0.020$ & $29.1878\pm0.0049$ \\
10,000 & 6 & 1 & 0 & 13,720 & $2.2161\pm0.0004$ & $13.495\pm0.006$ & $30.0195\pm0.0060$ \\
10,000 & 20 & 0 & 1372 & 0 & $-3.7200\pm0.0149$ & $15.578\pm0.020$ & $13.1682\pm0.0030$ \\
10,000 & 20 & 0.417 & 1372 & 980 & $-2.7402\pm0.0094$ & $15.610\pm0.013$ & $13.0495\pm0.0026$ \\
10,000 & 20 & 0.833 & 1372 & 6860 & $-0.0264\pm0.0122$ & $14.908\pm0.015$ & $12.9511\pm0.0025$ \\
10,000 & 20 & 0.909 & 1372 & 13,720 & $1.0580\pm0.0120$ & $14.347\pm0.016$ & $12.9201\pm0.0021$ \\
10,000 & 20 & 0.952 & 1372 & 27,440 & $1.8661\pm0.0092$ & $13.770\pm0.012$ & $12.8527\pm0.0015$ \\
10,000 & 20 & 1 & 0 & 13,720 & $2.8613\pm0.0004$ & $12.467\pm0.007$ & $12.4585\pm0.0019$
\enddata
\end{deluxetable*}
\endgroup

\par\ifdim\pagetotal>\pagegoal\else\clearpage\fi
\begingroup
\setlength{\tabcolsep}{39.26pt}
\startlongtable
\begin{deluxetable*}{cccc}
\tabletypesize{\footnotesize}
\def\arraystretch{1.5}
\tablecaption{\hsize=\textwidth Coefficients of $L_a$ and $L_b$ (Equations~(\ref{eq:la}) and (\ref{eq:lb})) of the thermodynamic model used to fit the coexistence surface (Appendix~\ref{app:model}). The coefficients without a unit are dimensionless, and $\exp(B_0-t)$ and $(t+B_3)P^2$ carry implicit units of kJ\,mol$^{-1}$ and kJ\,mol$^{-1}$\,GPa$^{-2}$. Because the medians of the single coefficients do not form a joint solution, the critical pressure computed from them differs from the plotted curve by up to 2\%.\label{tab:fitcoef}}
\tablehead{\colhead{Coefficient} & \colhead{Unit} & \colhead{Median} & \colhead{$2\sigma$ range}}
\startdata
$A_0$ & \nodata & $8.077$ & [$7.894$, $8.245$] \\
$A_1$ & kJ\,mol$^{-1}$ & $8.722$ & [$8.178$, $9.331$] \\
$A_2$ & kJ\,mol$^{-1}$\,GPa$^{-1}$ & $23.19$ & [$18.76$, $27.54$] \\
$A_3$ & kJ\,mol$^{-1}$\,GPa$^{-1}$ & $-184.4$ & [$-212.6$, $-158.1$] \\
$A_4$ & kJ\,mol$^{-1}$\,GPa$^{-2}$ & $-3.588$ & [$-4.112$, $-3.226$] \\
$A_5$ & kJ\,mol$^{-1}$\,GPa$^{-2}$ & $8.944$ & [$8.530$, $9.476$] \\
$A_6$ & kJ\,mol$^{-1}$\,GPa$^{-3}$ & $0.01231$ & [$0.009746$, $0.01515$] \\
$B_0$ & \nodata & $10.17$ & [$9.909$, $10.40$] \\
$B_1$ & \nodata & $7.883$ & [$7.690$, $8.118$] \\
$B_2$ & kJ\,mol$^{-1}$\,GPa$^{-1}$ & $42.81$ & [$39.42$, $46.35$] \\
$B_3$ & \nodata & $5.754$ & [$3.582$, $8.706$]
\enddata
\end{deluxetable*}
\endgroup

\clearpage
\bibliographystyle{aasjournal}
\bibliography{planet_evo}

\end{document}